\documentclass[11pt,reqno]{amsart}
\usepackage[utf8]{inputenc}
\usepackage[T1]{fontenc}
\usepackage{lmodern}
\usepackage{amsmath,amssymb,amsthm}
\usepackage{enumitem}
\usepackage[margin=1.15in]{geometry}
\usepackage[numbers,sort&compress]{natbib}
\usepackage[hidelinks]{hyperref}

\theoremstyle{plain}
\newtheorem{theorem}{Theorem}[section]
\newtheorem{proposition}[theorem]{Proposition}
\newtheorem{lemma}[theorem]{Lemma}
\newtheorem{corollary}[theorem]{Corollary}
\theoremstyle{definition}
\newtheorem{definition}[theorem]{Definition}
\newtheorem{algorithm}[theorem]{Algorithm}
\newtheorem{example}[theorem]{Example}
\newtheorem{remark}[theorem]{Remark}

\newcommand{\Z}{\mathbb{Z}}
\newcommand{\F}{\mathbb{F}}
\newcommand{\C}{\mathcal{C}}
\newcommand{\uno}{\mathbf{1}}
\newcommand{\BH}{\mathrm{BH}}
\DeclareMathOperator{\supp}{supp}
\DeclareMathOperator{\wt}{wt}

\DeclareMathOperator{\PAut}{PAut}
\DeclareMathOperator{\Hom}{Hom}
\DeclareMathOperator{\enc}{enc}
\DeclareMathOperator{\id}{id}
\renewcommand{\ker}{\operatorname{ker}}

\begin{document}

\title[Systematic encoding and permutation decoding for $\Z_{p^s}$-propelinear GH codes]{Systematic encoding and permutation decoding for $\Z_{p^s}$-propelinear generalized Hadamard codes}

\author{Jos\'e Andr\'es Armario}
\address{IMUS \& Departamento de Matem\'atica Aplicada I, Universidad de Sevilla, Avda. Reina Mercedes s/n, 41012 Sevilla, Spain}
\email{armario@us.es}

\author{Ivan Bailera}
\address{Centro Universitario de la Defensa, Ctra. de Huesca s/n, 50090 Zaragoza, Spain}
\address{Instituto Universitario de Matem\'aticas y Aplicaciones (IUMA), Universidad de Zaragoza, Pedro Cerbuna 12, 50009 Zaragoza, Spain}
\email{bailera@unizar.es}

\date{December 23, 2026}

\keywords{Butson Hadamard matrix, propelinear code, generalized Hadamard code, systematic encoding, permutation decoding, generalized Gray map, information set}
\subjclass[2020]{94B35, 94B60, 05B20}

\begin{abstract}
Systematic encodings and a syndrome-free permutation decoding method are known for $\Z_{p^s}$-linear generalized Hadamard codes. In previous work with R.~Egan, we showed that the images of Butson Hadamard full propelinear (BHFP) codes of length $n$ over $\Z_{p^s}$ under a generalized Gray map are generalized Hadamard codes over $\Z_p$, and that in the additive case, these coincide with $\Z_{p^s}$-linear generalized Hadamard codes. We extend systematic encoding and permutation decoding to $\Z_{p^s}$-propelinear generalized Hadamard codes, that is, to the Gray images of BHFP codes  over $\Z_{p^s}$ beyond the additive case, where $p$ is prime. A systematic Gray image requires $n=p^m$, although examples for $p=2,5,7$ show that this condition is not sufficient. For $n=p$, for additive codes, and for Kronecker products, we provide explicit information sets and a systematic encoding algorithm, yielding infinite families of non-additive BHFP codes with systematic Gray images. For decoding, the permutation $\pi_x$ associated with the propelinear structure fixes the code if and only if $x$ lies in its kernel, while the isometry $v\mapsto x\star v$ induces an isometry on the Gray image if and only if the entries of $x$ belong to a certain subgroup $E$ of $\Z_{p^s}$. These induced isometries yield an explicit permutation decoding algorithm. In particular, for $p^s=4$ their permutations act regularly on the coordinates, and $2n$ of these isometries suffice to correct all errors of weight up to $\min(\lfloor(2n-1)/(m+2)\rfloor,t)$, where $t$ is the packing radius. Finally, we illustrate our results with small examples over $\Z_9$ and $\Z_4$, including a non-additive code.
\end{abstract}

\maketitle

\section{Introduction}

 Permutation decoding was introduced by Prange \cite{Pra62} and developed by MacWilliams \cite{MacW64}. It uses a set of permutations that fix the code, a PD-set, to move the errors out of an information set. For a linear code, the weight of the syndrome tells whether the information coordinates are correct. For a nonlinear code there is no syndrome. This is often the case for the Gray images of codes over rings. Bernal, Borges, Fern\'andez-C\'ordoba and Villanueva replaced the syndrome by a systematic encoder: if a received word $r$ has at most $t$ errors, where $t$ is the packing radius, then its  information coordinates are correct if and only if $r$ is within distance $t$ of the codeword that agrees with $r$ on the information set \cite[Theorem~3]{BBFV}. They proved that $\Z_2\Z_4$-linear codes are systematic \cite[Theorem~2]{BBFV}. Torres-Mart\'in and Villanueva extended both results to the $\Z_{p^s}$-linear codes \cite[Theorems~6 and~8]{TMV22}. PD-sets for $\Z_4$-linear Hadamard codes and for $\Z_{p^s}$-linear generalized Hadamard codes are constructed in \cite{BV,BV19,TMV,RTMV}.

A Butson Hadamard matrix $H\in\BH(n,k)$ is an $n\times n$ matrix whose entries are complex $k$th roots of unity and which satisfies $HH^*=nI$, where $H^*$ is the conjugate transpose of $H$ and $I$ is the identity matrix \cite{Butson}. Its rows, written over $\Z_k$, together with their translates by the multiples of the all-one vector, form the BH-code $\C_H$. In \cite[Corollary~5]{ABE23}, together with R.~Egan, we proved that, if $H$ is cocyclic over a group $G$ of order $n$, then $\C_H$ is \emph{full propelinear}, as for generalized Hadamard matrices \cite{ABE21}. These are the BHFP codes.
In general, these codes are not additive \cite[Example~6]{ABE23}; nevertheless, one of their main advantages is that they can be completely described by generating codewords and group relations, much like generator matrices do for linear codes. However, an analogous notion of a parity-check matrix is unknown, which precludes syndrome-based decoding for both BHFP codes and their Gray map images. Consequently, a decoding method that does not use syndromes is needed. Here we will study this problem for the Gray image of BHFP codes when $k=p^s$ is a prime power.

For $k=p^s$, the Gray image $\Phi(\C_H)$ of any BHFP code is a generalized Hadamard code over the finite field $\Z_p$ \cite[Theorem~3 and Corollary~2]{ABE23}. We call these images \emph{$\Z_{p^s}$-propelinear generalized Hadamard codes} (Section~\ref{sec:gray}).
When the BHFP codes are additive, they are the $\Z_{p^s}$-additive generalized Hadamard codes \cite[Remark~5, Proposition~1 and Theorem~2]{ABE23}, and their Gray images are the $\Z_{p^s}$-linear generalized Hadamard codes of \cite{BFV22}. These include the $\Z_{2^s}$-linear Hadamard codes \cite{FVV}, in particular the $\Z_4$-linear Hadamard codes \cite{Kro01,BV}, and, for $s=1$, the first-order Reed--Muller codes \cite[Remark~1]{ABE23}. For them, the decoding methods of \cite{TMV22} and \cite{BV,BV19,TMV,RTMV} apply. These methods rest on the additive structure: a generator matrix in standard form, and permutation automorphisms.

Our aim is to extend the systematic encoding and the permutation decoding of \cite{BBFV,TMV22} to $\Z_{p^s}$-propelinear generalized Hadamard codes, with the propelinear structure in place of the additive one. Two questions arise. Is the Gray image $\Phi(\C_H)$ systematic? Every linear code over $\Z_p$ is systematic.
A nonlinear code need not be systematic, even if its size is a power of $p$ \cite[Section~I]{TMV22}, \cite{AS96}. And which maps of the propelinear structure can serve as a PD-set?

Section~\ref{sec:info} answers the first question. A systematic Gray image needs $n=p^m$ (Proposition~\ref{prop:necessary}), and this condition is not sufficient (Examples~\ref{ex:nonsysodd} and~\ref{ex:nonsys32}). We give explicit information sets for additive codes (Theorem~\ref{thm:additive}), which include all codes with $n=p$ (Proposition~\ref{prop:mone}), and for Kronecker products (Theorem~\ref{thm:product}). This gives infinite families of non-additive BHFP codes with systematic Gray images. Section~\ref{sec:enc} gives a systematic encoding algorithm. Section~\ref{sec:dec} answers the second question. As for binary propelinear codes \cite[Lemma~5.1]{BMRS12}, the permutation $\pi_x$ fixes $\C$ if and only if $x$ lies in the kernel of $\C$ (Proposition~\ref{prop:paut}). The isometry $v\mapsto x\star v$ passes to the Gray image if and only if the entries of $x$ lie in a subgroup $E$ of $\Z_{p^s}$ (Proposition~\ref{prop:E} and Theorem~\ref{thm:trials}). These isometries are the trials of a decoding algorithm. For $p^s=4$, and for $s=1$, their permutations
act regularly on the $N=np^{s-1}$ coordinates of $\Phi(\C)$, and $N$ of these trials correct every error of weight at most $\min(\lfloor(N-1)/(m+s)\rfloor,t)$ (Proposition~\ref{prop:z4radius}). For $s\ge2$ and $p^s\ne4$ they do not reach the packing radius in general (Proposition~\ref{prop:limit}). Three small codes, over $\Z_9$ and $\Z_4$, go through the three steps. For the non-additive one we decode a word with three errors, which the permutations from the kernel cannot correct. For $a\in p^{s-1}\Z_{p^s}$, the identity~\eqref{eq:pass} is \cite[Corollary~5]{BFV22}, and for $p=2$ a form of it is in \cite{FVV}. Theorem~\ref{thm:additive} is a special case of \cite[Theorem~6]{TMV22}. The other results of Section~\ref{sec:iso}, Proposition~\ref{prop:additive}, Theorem~\ref{thm:product} and Algorithm~\ref{alg:enc} are new, to our knowledge.

\section{Preliminaries and notation}\label{sec:prelim}

This section serves a dual purpose: first, to introduce all the necessary notions to make the paper as self-contained as possible, and second, to establish the notation used throughout.
\subsection{Systematic codes and permutation decoding}
Let $p$ be a prime and $X$ a finite set. We write $\Z_p^X$ for the  vectors $w=(w(o))_{o\in X}$, $d(u,w)$ for the Hamming distance and $\wt(w)$ for the Hamming weight. For $J\subseteq X$, $w|_J$ is the restriction of $w$ to $J$. A permutation $P$ of $X$ acts by $w\mapsto w\circ P$, so that $\supp(w\circ P)=P^{-1}(\supp w)$. For permutations $P$ of $X$ and $\rho_o$ of $\Z_p$ ($o\in X$), the map $w\mapsto(\rho_o(w(P(o))))_{o\in X}$ preserves the Hamming distance. We call these maps \emph{isometries} of $\Z_p^X$. An isometry is \emph{affine} if every $\rho_o$ is a translation. Then it has the form $\psi(w)=c+w\circ P$ with $c\in\Z_p^X$, and $\psi^{-1}(w)=(w-c)\circ P^{-1}$. For two affine isometries,
\begin{equation}\label{eq:compose}
(c_1+(\cdot)\circ P_1)\circ(c_2+(\cdot)\circ P_2)\colon w\mapsto c_1+c_2\circ P_1+w\circ(P_2\circ P_1).
\end{equation}
A code is a subset $D\subseteq\Z_p^X$. An isometry $\psi$ \emph{fixes} $D$ if $\psi(D)=D$. The permutation automorphism group $\PAut(D)$ is the group of the permutations $P$ with $D\circ P=D$. For a code $D$ over $\Z_q$ (with $q$ any positive integer) with $0\in D$, the \emph{kernel} is $\ker(D)=\{x\in D:\ x+D=D\}$, as for binary codes \cite{VZP}. It is a subgroup of $(\Z_q^X,+)$. The code is \emph{additive} if it is a subgroup of $\Z_q^X$, that is, if $\ker(D)=D$.

\begin{definition}\label{def:info}
Let $D\subseteq\Z_p^X$. A set $J\subseteq X$ is an \emph{information set} of $D$ if the restriction $D\to\Z_p^J$, $w\mapsto w|_J$, is a bijection. Then $|D|=p^{|J|}$, and the inverse $\enc_J\colon\Z_p^J\to D$ of the restriction is the \emph{systematic encoding} for $J$. The code is \emph{systematic} if it has an information set.
\end{definition}

Let $D$ be a code with minimum distance $d(D)$, and let $t=\lfloor(d(D)-1)/2\rfloor$ be its packing radius. So $d(D)\ge2t+1$.

\begin{theorem}[{\cite[Theorem~8]{TMV22}, and \cite[Theorem~3]{BBFV} for $p=2$}]\label{thm:criterion}
Let $D$ be systematic, let $J$ be an information set, and let $r=x+e$ with $x\in D$ and $\wt(e)\le t$. Then $r|_J=x|_J$ if and only if $d(r,\enc_J(r|_J))\le t$.
\end{theorem}
\begin{proof}
If $r|_J=x|_J$, then $\enc_J(r|_J)=x$, and $d(r,x)=\wt(e)\le t$. Conversely, let $x'=\enc_J(r|_J)$ with $d(r,x')\le t$. Then $d(x',x)\le d(x',r)+d(r,x)\le2t<d(D)$. So $x'=x$, and $r|_J=x'|_J=x|_J$.
\end{proof}

In \cite{BBFV,TMV22} the trials are permutations in $\PAut(D)$. We use affine isometries that fix $D$. They include the maps $w\mapsto w\circ P$ with $P\in\PAut(D)$. Conversely, let $0\in D$, and let $\psi(w)=c+w\circ P$ fix $D$. Then $c=\psi(0)\in D$, and $c+D\circ P=\psi(D)=D$, so $D\circ P=-c+D$. Hence $P\in\PAut(D)$ if and only if $-c+D=D$, that is, $c+D=D$. As $c\in D$, this means that $c\in\ker(D)$. If $D$ is linear, then $\ker(D)=D$, and so $P\in\PAut(D)$. If $D$ is not linear, $P$ need not lie in $\PAut(D)$ (Example~\ref{ex:bh84-dec}). A list of affine isometries $\psi(w)=c_\psi+w\circ P_\psi$ that fix $D$ is a list of \emph{trials}.

\begin{algorithm}[Permutation decoding with affine isometries]\label{alg:pd}
Input: $r\in\Z_p^X$, an information set $J$ of $D$ with its encoding, the packing radius $t$ of $D$, and a list $S$ of trials. For each $\psi\in S$ in order: let $r'=\psi(r)$ and $c'=\enc_J(r'|_J)$; if $d(r',c')\le t$, return $\psi^{-1}(c')$. If no trial succeeds, report a failure.
\end{algorithm}

\begin{proposition}\label{prop:pd}
Let $J$ be an information set of $D$, let $r=x+e$ with $x\in D$ and $\wt(e)\le t$, and let $\psi(w)=c+w\circ P$ be an affine isometry that fixes $D$.
\begin{enumerate}[label=\textup{(\alph*)}]
\item The trial for $\psi$ succeeds if and only if $\supp(e)\cap P(J)=\emptyset$. Then it returns $x$.
\item Let $\tau$ be the least size of a set of coordinates that meets $P_\psi(J)$ for every $\psi\in S$. If $\wt(e)<\tau$, Algorithm~\ref{alg:pd} returns $x$. If $\tau\le t$, there is an error $e$ of weight $\tau$ for which no trial succeeds.
\end{enumerate}
\end{proposition}
\begin{proof}
(a) Since $\psi(r)=c+x\circ P+e\circ P=\psi(x)+e\circ P$, the word $\psi(r)$ is the codeword $\psi(x)$ plus an error of weight $\wt(e)\le t$. By Theorem~\ref{thm:criterion}, $d(\psi(r),\enc_J(\psi(r)|_J))\le t$ if and only if $\psi(r)|_J=\psi(x)|_J$. This means $(e\circ P)|_J=0$, that is, $e(P(j))=0$ for every $j\in J$, that is, $\supp(e)\cap P(J)=\emptyset$. Then $\enc_J(\psi(r)|_J)=\enc_J(\psi(x)|_J)=\psi(x)$, and the trial returns $\psi^{-1}(\psi(x))=x$.

(b) Let $\wt(e)<\tau$. Then $\supp(e)$ has fewer than $\tau$ elements, so it does not meet every $P_\psi(J)$, and some trial succeeds by (a). Every trial that succeeds returns $x$, by (a). So the algorithm returns $x$. Now let $\tau\le t$. Let $U$ be a set of $\tau$ coordinates that meets every $P_\psi(J)$, and let $e$ be the vector with $e(o)=1$ for $o\in U$ and $e(o)=0$ otherwise. Then $\wt(e)=\tau\le t$, and every trial fails by (a).
\end{proof}

This is the defining property of PD-sets \cite{MacW64}, written for affine isometries. The proof also works for every isometry that fixes $D$. As in \cite{KMM06,BV,RTMV}, we call $S$ an \emph{$\eta$-PD-set}, for $\eta\le t$, if every set of $\eta$ coordinates is disjoint from some $P_\psi(J)$, $\psi\in S$. This means that $\eta<\tau$, and then the trials correct every error of weight at most $\eta$, by (b).

\subsection{Butson Hadamard matrices and BHFP codes}\label{sec:bhfp}
Let $k\ge2$ and $\zeta_k=e^{2\pi i/k}$. A matrix $H\in\BH(n,k)$ has entries in $\langle\zeta_k\rangle$ and satisfies $HH^*=nI$ \cite{Butson}. Write $H=(\zeta_k^{\ell_{ij}})$ with $\ell_{ij}\in\Z_k$, and assume that $H$ is dephased, that is, its first row and first column are all-one. Let $F_H\subseteq\Z_k^n$ be the set of the rows $(\ell_{ij})_j$. The \emph{BH-code} of $H$ is
\[
\C_H=\bigcup_{\lambda\in\Z_k}(F_H+\lambda\uno),
\]
where $\uno$ is the all-one vector \cite[Definition~1]{ABE23}. A code $\C\subseteq\Z_k^n$ with $0\in\C$ is \emph{propelinear} if for every $x\in\C$ there is a permutation $\pi_x$ of the coordinates such that $x+\pi_x(\C)=\C$, and $\pi_{x\star v}=\pi_x\circ\pi_v$ for all $x,v\in\C$, where $x\star v=x+\pi_x(v)$. Then $(\C,\star)$ is a group. Propelinear codes were introduced for binary codes in \cite{RBH89}. The code is \emph{full propelinear} if moreover $\pi_x=\id$ for $x\in\Z_k\uno$, and $\pi_x$ fixes no coordinate for $x\notin\Z_k\uno$ \cite{RS14}, \cite[Definitions~2 and~3]{ABE23}. If $H$ is cocyclic, $\C_H$ is full propelinear \cite[Corollary~5]{ABE23}. It is then a \emph{BHFP code}. Conversely, if $\C_H$ is full propelinear and $H$ is row and column balanced, then $H$ is cocyclic \cite[Corollary~6]{ABE23}. Here $H$ is \emph{row and column balanced} if every value of $\Z_k$ occurs equally often in the difference of two distinct rows, or of two distinct columns, of $(\ell_{ij})$. Every $H\in\BH(n,k)$ with $k$ prime is row and column balanced \cite[Section~4]{ABE23}. We only consider the BHFP codes $\C_H$ with $H$ cocyclic, and we recall their structure from \cite{ABE23}.

Throughout, $G$ is a finite group of order $n$ with identity $1$, and $k\ge2$. Vectors of $\Z_k^n$ are indexed by $G$, and $\uno$ is the all-one vector. A normalized \emph{$2$-cocycle} is a map $f\colon G\times G\to\Z_k$ with $f(1,g)=f(g,1)=0$ and
\begin{equation}\label{eq:cocycle}
f(g,h)+f(gh,l)=f(h,l)+f(g,hl)\qquad(g,h,l\in G).
\end{equation}
It defines $M_f=(\zeta_k^{f(g,h)})_{g,h\in G}$.  The cocycle is \emph{orthogonal} if $M_f$ is a $\BH(n,k)$ matrix \cite{dLF,Horadam}. Let $f$ be orthogonal. For $g\in G$ let $f_g(z)=f(g,z)$ be the row of $g$, and let
\[
\C=\C_f=\{f_g+\lambda\uno:\ g\in G,\ \lambda\in\Z_k\}.
\]
For $x=f_g+\lambda\uno$ we write $\gamma(x)=g$, $\pi_x=\pi_g$, where $\pi_g(v)(z)=v(gz)$, and
\[
x\star v=x+\pi_x(v)\qquad(v\in\Z_k^n,\, z\in G).
\]
We use the following facts. Facts \ref{F2} and \ref{F3} are in \cite{ABE23}. Facts \ref{F1} and \ref{F4} are standard consequences of $M_fM_f^*=nI$ and of $f(g,1)=0$.

\begin{lemma}\label{lem:facts}
Let $f$ be an orthogonal cocycle.
\begin{enumerate}[label=\textup{(F\arabic*)}]
\item\label{F1} The words $f_g+\lambda\uno$ are pairwise distinct, so $|\C|=kn$ and $\gamma$ is well defined.
\item\label{F2} For $x=f_g+\lambda\uno$ and $v=f_h+\mu\uno$, $x\star v=f_{hg}+(\lambda+\mu+f(h,g))\uno$ and $\pi_{x\star v}=\pi_x\circ\pi_v$ \cite[Proposition~7]{ABE23}. So $\gamma(x\star v)=\gamma(v)\gamma(x)$. And $(\C,\star)$ is a group with identity $0$ \cite[Corollary~5]{ABE23}.
\item\label{F3} For $x\in\C$, the map $\theta_x\colon v\mapsto x\star v$ is a bijection of $\Z_k^n$ that preserves the Hamming distance and fixes $\C$ \cite[Definitions~2 and~3, and Corollary~5]{ABE23}.
\item\label{F4} $M_f^*M_f=nI$. Hence $\sum_{g\in G}\zeta_k^{f(g,z)-f(g,z')}=0$ for $z\ne z'$.
\end{enumerate}
\end{lemma}

By \ref{F2} and \ref{F3}, $\C_f$ is the BH-code $\C_H$ of $H=M_f$, with its rows and columns ordered by $G$, and the permutations $\pi_x$ give its full propelinear structure \cite[Corollary~5]{ABE23}. From now  on, we write $\C$ for $\C_f=\C_H$ when $f$ is fixed.

\subsection{The generalized Gray map}\label{sec:gray}
From now on $k=p^s$ with $s\ge1$. We use the generalized Gray map of \cite[Section~3]{ABE23}, which for $p=2$ is the map of Carlet \cite{Carlet}, and for odd $p$ is of the type given in \cite{SWK19}. Let $Y=\Z_p^{s-1}$, with elements $y=(y_0,\dots,y_{s-2})$, and let $e_0,\dots,e_{s-2}$ be its unit vectors. For $s=1$, $Y$ has one element. Write $b\in\Z_{p^s}$ as $b=\sum_{i=0}^{s-1}b_ip^i$ with $0\le b_i<p$. The map sends $b$ to the word $\varphi(b)\in\Z_p^Y$ with
\[
\varphi(b)_y=b_{s-1}+\sum_{i=0}^{s-2}b_iy_i\qquad(y\in Y).
\]
In \cite{ABE23} the coordinates of each block are in another order, which plays no role in the results of \cite{ABE23} that we use. We index them by $Y$, as in \cite[(1)]{TMV22}, where the coordinate $y$ has position $1+\sum_iy_ip^i$. For $s=1$, $\varphi$ is the identity of $\Z_p$. For $p^s=4$ it is $0\mapsto00$, $1\mapsto01$, $2\mapsto11$, $3\mapsto10$. As in \cite{ABE23}, let $\Phi\colon\Z_{p^s}^n\to\Z_p^{G\times Y}$, $\Phi(v)(z,y)=\varphi(v(z))_y$. Its length is $N=np^{s-1}$. The \emph{block} of $z\in G$ is $\{z\}\times Y$. Let
\[
L=\{{\bf 0},e_0,\dots,e_{s-2}\}\subseteq Y.
\]
For $s=1$, $L=Y$. For $s\ge2$, in the numbering of \cite[(1)]{TMV22}, $L$ is the set of positions $L_s=\{1,p^0+1,p^1+1,\dots,p^{s-2}+1\}$ of \cite[Proposition~2]{TMV22}.

\begin{lemma}\label{lem:gray}
The map $\varphi$ has the following properties.
\begin{enumerate}[label=\textup{(\alph*)}]
\item $\varphi$ is injective, and $L$ is an information set of the code $\varphi(\Z_{p^s})$, which has $p^s$ words \cite[Proposition~2]{TMV22}.
\item $\varphi(b+cp^{s-1})=\varphi(b)+c\uno$ for $b\in\Z_{p^s}$ and $c\in\Z_p$ \cite[Lemma~1]{BFV22}.
\end{enumerate}
\end{lemma}

\begin{theorem}[{\cite[Theorem~3 and Corollary~2]{ABE23}}]\label{thm:GH} Let $\C$ be a BHFP code of length $n$ over $\Z_{p^s}$. Then
$\Phi(\C)$ is a generalized Hadamard code over $\Z_p$ of length $N=p^{s-1}n$ with $p^sn$ codewords. Its minimum distance is $N(p-1)/p$.
\end{theorem}
So $\Phi(\C)$ corrects $t=\lfloor(N(p-1)/p-1)/2\rfloor$ errors. For $p^s=4$, $N=2n$ and $t=\lfloor(n-1)/2\rfloor$.
In accordance with the definition of $\Z_{p^s}$-linear generalized Hadamard codes \cite{BFV22}, we introduce the following notion.
\begin{definition}
    Under the hypothesis of Theorem \ref{thm:GH},  $\Phi(\C)$ is said to be a \emph{$\Z_{p^s}$-propelinear generalized Hadamard code}.
\end{definition}
Let us point out that $\Phi(\C)$ does not need to be propelinear itself \cite[Section~5]{ABE23}.
Orthogonality over $\Z_{p^s}$ is tested with the following lemma.

\begin{lemma}\label{lem:balanced}
Let $\zeta=\zeta_{p^s}$, let $(d_j)_j$ be a finite family of elements of $\Z_{p^s}$, and let $N_c$ be the number of indices $j$ with $d_j=c$.
\begin{enumerate}[label=\textup{(\alph*)}]
\item If $\sum_j\zeta^{d_j}=0$, then $N_c=N_{c+p^{s-1}}$ for every $c\in\Z_{p^s}$.
\item Conversely, if $N_c=N_{c+p^{s-1}}$ for every $c$, then $\sum_j\zeta^{d_j}=0$.
\end{enumerate}
\end{lemma}
\begin{proof}
By the theorem of R\'edei, de Bruijn and Schoenberg \cite[Theorem~2.2]{LL00}, applied to the $p^s$th roots of unity, the vectors $(a_c)_{c\in\Z_{p^s}}$ of integers with $\sum_ca_c\zeta^c=0$ are the integer combinations of the indicator vectors of the cosets of $p^{s-1}\Z_{p^s}$. These combinations are the vectors with $a_c=a_{c+p^{s-1}}$ for every $c$. Apply this to $a_c=N_c$, as $\sum_j\zeta^{d_j}=\sum_cN_c\zeta^c$.
\end{proof}

\subsection{Three examples}\label{sec:examples}
We follow three small codes through Sections~\ref{sec:info}, \ref{sec:enc} and~\ref{sec:dec}. In all of them $s=2$, so $Y=\Z_p$ and $L=\{0,1\}$. We number the coordinate $(z,y)$ of $\Phi(\C)$ as $pi+y+1$, where $i$ is the position of $z$ in the given order of $G$, counting from $0$.

\begin{example}\label{ex:z9}
Let $p=3$, so that $k=9$, and let $G=\langle\omega\rangle$ be cyclic of order $n=3$, ordered as $1,\omega,\omega^2$. Let $f(\omega^i,\omega^j)=3ij\in\Z_9$. It is bilinear in the exponents, so it is a normalized cocycle, and $M_f=(\zeta_9^{3ij})$ is the Fourier matrix of order $3$ embedded in $\BH(3,9)$. The rows $f_1=(0,0,0)$, $f_\omega=(0,3,6)$ and $f_{\omega^2}=(0,6,3)$ form a subgroup of $\Z_9^3$, so $\C$ is closed under addition, that is, additive. Here $\varphi(b)=(b_1,\,b_1+b_0,\,b_1+2b_0)$ for $b=b_0+3b_1$. The Gray image has length $9$, $27$ words and minimum distance $6$ (Theorem~\ref{thm:GH}), so $t=2$.
\end{example}

\begin{example}\label{ex:z2z4}
Let $p=2$, so that $k=4$, and let $G=\Z_2\times\Z_4$, ordered as $(0,0)$, $(0,1)$, $(0,2)$, $(0,3)$, $(1,0)$, \dots, $(1,3)$. Let $f((g_1,g_2),(h_1,h_2))=2g_1h_1+g_2h_2\in\Z_4$. It is bilinear, so it is a normalized cocycle, and $M_f\in\BH(8,4)$ is the Kronecker product of the Fourier matrices of orders $2$ and $4$. Let $a_1=f_{(1,0)}$ and $a_2=f_{(0,1)}$, of orders $2$ and $4$. Then $f_g=g_1a_1+g_2a_2$, and these $8$ rows are distinct by \ref{F1}. So the rows form the subgroup $F_H=\langle a_1\rangle\oplus\langle a_2\rangle$, and $\C$ is additive. The Gray image has length $16$, $32$ words and minimum distance $8$, so $t=3$.
\end{example}

\begin{example}\label{ex:bh84}
Let $p=2$, so that $k=4$, and let $G=\langle\xi\rangle$ be cyclic of order $8$, ordered as $1,\xi,\dots,\xi^7$. The matrix $H\in\BH(8,4)$ of \cite[Examples~6 and~7]{ABE23} is $M_f$ for the cocycle $f$ with
\[
\bigl(f(\xi^i,\xi^j)\bigr)_{0\leq i,j\leq 7}=\begin{pmatrix}
0&0&0&0&0&0&0&0\\
0&1&3&0&2&3&1&2\\
0&3&2&1&0&3&2&1\\
0&0&1&1&2&2&3&3\\
0&2&0&2&0&2&0&2\\
0&3&3&2&2&1&1&0\\
0&1&2&3&0&1&2&3\\
0&2&1&3&2&0&3&1
\end{pmatrix},
\]
whose row $i$ is $f_{\xi^i}$. We checked that $f$ satisfies \eqref{eq:cocycle} and is orthogonal. The code $\C$ is not additive: $2f_\xi=(0,2,2,0,0,2,2,0)$ is not a codeword \cite[Example~6]{ABE23}. The Gray image has length $16$, $32$ words and minimum distance $8$, so $t=3$. The group $(\C,\star)$ is isomorphic to $\Z_8\times\Z_4$, with generators $a=f_\xi=(0,1,3,0,2,3,1,2)$ and $\uno$ \cite[Example~7]{ABE23}.
\end{example}

\begin{remark}
    Throughout the remainder of the paper, we  will refer to the objects introduced in this section with the notation established here, mostly without explicit mention.
\end{remark}

\section{Systematic Gray images and their information sets}\label{sec:info}

\subsection{Additive BHFP codes}\label{sec:additive}
The additive BHFP codes are the known case. Their Gray images are $\Z_{p^s}$-linear, so they are systematic \cite[Theorem~6]{TMV22}. The kernel and the rank of binary Hadamard codes are studied in \cite{PRV05}, and those of binary Hadamard full propelinear codes in \cite{RS18,BBR21}. The results of this subsection hold for every $k$.

\begin{lemma}\label{lem:kernel}
Let $R=\{g\in G:\ f_g\in\ker(\C)\}$. Then,
\begin{enumerate}[label=\textup{(\alph*)}]
\item For $g\in G$ and $\lambda\in\Z_k$, $f_g+\lambda\uno\in\ker(\C)$ if and only if $f_g\in\ker(\C)$. So $\ker(\C)=\{f_g+\lambda\uno:\ g\in R,\ \lambda\in\Z_k\}$, and $|\ker(\C)|=k|R|$.
\item $\C$ is additive if and only if $R=G$.
\end{enumerate}
\end{lemma}
\begin{proof}
(a) By the definition of $\C$, $\lambda\uno+\C=\C$, so $\lambda\uno\in\ker(\C)$. As $\ker(\C)$ is a group, this gives the equivalence, and \ref{F1} gives the count. (b) $\C$ is additive if and only if $\ker(\C)=\C$, that is, by (a) and \ref{F1}, if and only if $|R|=n$.
\end{proof}
Let us recall that $F_H=\{f_g:\ g\in G\}$ is the set of the rows of $H=M_f$ in logarithmic form.
\begin{proposition}\label{prop:additive}
$\C$ is additive if and only if $F_H$ is a subgroup of $\Z_k^n$. In that case: \textup{(a)} $\C=F_H\oplus\Z_k\uno$; \textup{(b)} for $z\in G$, the map $\beta(z)\colon F_H\to\Z_k$, $a\mapsto a(z)$, is a homomorphism, and $\beta\colon G\to\Hom(F_H,\Z_k)$ is a bijection; \textup{(c)} $M_f$ is, up to the order of its rows and columns, the character table of $F_H$, that is, a Kronecker product of Fourier matrices.
\end{proposition}
\begin{proof}
If $\C$ is additive and $g,h\in G$, then $f_g+f_h\in\C$, that is, $f_g+f_h=f_u+\lambda\uno$ for some $u$ and $\lambda$. At the coordinate $1$ this gives $\lambda=0$, so $f_g+f_h\in F_H$. As $F_H$ is finite and closed under addition, it is a subgroup. Conversely, if $F_H$ is a subgroup, then $\C=F_H+\Z_k\uno$ is a sum of two subgroups, hence a subgroup. (a) The sum is direct: if $f_g=\lambda\uno$, then $\lambda=f_g(1)=0$.

(b) Each $\beta(z)$ is a homomorphism, because $(a+a')(z)=a(z)+a'(z)$. If $\beta(z)=\beta(z')$, then $f(g,z)=f(g,z')$ for all $g$. The sum in \ref{F4} is then $n\ne0$, so $z=z'$. By \ref{F1}, $|F_H|=n$. The exponent of $F_H$ divides $k$, so $F_H\cong\bigoplus_j\Z_{d_j}$ with $d_j\mid k$. The homomorphisms $\Z_d\to\Z_k$, for $d\mid k$, are given by the image of $1$, which can be any of the $d$ elements $x$ with $dx=0$. So $|\Hom(F_H,\Z_k)|=\prod_j|\Hom(\Z_{d_j},\Z_k)|=\prod_jd_j=n$, and $\beta$ is a bijection.

(c) The entry $(g,z)$ of $M_f$ is $\zeta_k^{\beta(z)(f_g)}$. As the exponent of $F_H$ divides $k$, the characters of $F_H$ are the maps $a\mapsto\zeta_k^{\chi(a)}$, $\chi\in\Hom(F_H,\Z_k)$. By \ref{F1} and (b), $M_f$ is then the character table of $F_H$, with its rows indexed by the $f_g$ and its columns by the $\beta(z)$. For $F_H\cong\bigoplus_j\Z_{d_j}$, it is the Kronecker product of the character tables of the $\Z_{d_j}$, which are the Fourier matrices $(\zeta_{d_j}^{ab})_{a,b\in\Z_{d_j}}$.
\end{proof}

Proposition~\ref{prop:additive} shows that every additive BHFP code comes from a Kronecker product of Fourier matrices, as the $\Z_{p^s}$-additive generalized Hadamard codes of \cite{BFV22} do \cite[Remark~5, Proposition~1 and Theorem~2]{ABE23}.

Additivity does not make $f$ bilinear, nor $F_H$ isomorphic to $G$. Let $G=\Z_4$, $k=2$ and $f(g,h)=\phi(g)+\phi(h)-\phi(g+h)$, with $(\phi(0),\phi(1),\phi(2),\phi(3))=(0,0,0,1)$. As $\phi(0)=0$, $f$ is a normalized cocycle (Section~\ref{sec:nonsys}). Its rows $f_0,\dots,f_3$ are $0000$, $0011$, $0101$ and $0110$. So $M_f$ is a Hadamard matrix, and $F_H\cong\Z_2^2$ is a subgroup, so $\C$ is additive. But $f(1,2)=1\ne0=f(1,1)+f(1,1)$.

\subsection{Necessary conditions and \texorpdfstring{$L$}{L}-normal information sets}\label{sec:necessary}

\begin{proposition}\label{prop:necessary}
If $\Phi(\C)$ is systematic, then $n=p^m$ for some $m\ge0$, and every information set has $m+s$ coordinates.
\end{proposition}
\begin{proof}
$\Phi$ is injective (Lemma~\ref{lem:gray}(a)), so $|\Phi(\C)|=|\C|=p^sn$ by \ref{F1}. If $J$ is an information set, then $p^sn=p^{|J|}$. So $n=p^{|J|-s}$.
\end{proof}

From now on $n=p^m$. For a set $J$ of coordinates of $\Phi(\C)$, let $Y_J=\{y\in Y:\ (1,y)\in J\}$ be its trace on the block of the identity.

\begin{lemma}\label{lem:move}
Information sets have the following properties.
\begin{enumerate}[label=\textup{(\alph*)}]
\item Let $D\subseteq\Z_p^X$ and let $\psi(w)=c+w\circ P$ be an affine isometry that fixes $D$. If $J$ is an information set of $D$, so is $P(J)$.
\item Let $s=1$. If $\C$ is systematic, it has an information set that contains the coordinate $1$.
\end{enumerate}
\end{lemma}
\begin{proof}
(a) For $w\in D$, $\psi(w)|_J=c|_J+(w\circ P)|_J$, and $(w\circ P)(j)=w(P(j))$. As $\psi$ is a bijection of $D$, $\{\psi(w)|_J:w\in D\}=D|_J=\Z_p^J$. So $\{(w(P(j)))_{j\in J}:w\in D\}=\Z_p^J$, that is, the restriction to $P(J)$ maps $D$ onto $\Z_p^{P(J)}$. As $|D|=p^{|J|}=p^{|P(J)|}$, it is a bijection.

(b) Let $J$ be an information set and $j\in J$. For $s=1$, $\Phi$ is the identity, and $\theta_x(w)=x+\pi_x(w)=x+w\circ P$, with $P(z)=\gamma(x)z$, is an affine isometry that fixes $\C$ \ref{F3}. Take $x=f_{j^{-1}}$. Then $P(z)=j^{-1}z$. By (a), $P(J)=j^{-1}J$ is an information set, and it contains $j^{-1}j=1$.
\end{proof}

\begin{definition}\label{def:normal}
An information set $J$ of $\Phi(\C)$ is \emph{$L$-normal} if its coordinates in the block of the identity are exactly the $(1,y)$ with $y\in L=\{{\bf 0},e_0,\dots,e_{s-2}\}$, that is, if $Y_J=L$.
\end{definition}

For every codeword $\Phi(f_g+\lambda\uno)$, the block of $1$ is $\varphi(\lambda)$, and its values on $L$ determine $\lambda$ (Lemma~\ref{lem:gray}(a)). Algorithm~\ref{alg:enc} starts from them. For $s=1$, $L=Y$ has one element, so $J$ is $L$-normal if and only if $1\in J$, and every systematic $\C$ has an $L$-normal information set by Lemma~\ref{lem:move}(b). For $p^s=4$, $L=Y=\Z_2$, so $J$ is $L$-normal if and only if it contains the block of $1$.

\subsection{Explicit information sets}\label{sec:explicit}
We give explicit information sets in three cases: $n=p$, additive codes, and Kronecker products. Every code with $n=p$ is additive (Proposition~\ref{prop:mone}(b)), so only the products give non-additive codes.

\begin{proposition}\label{prop:mone}
Let $n=p$.
\begin{enumerate}[label=\textup{(\alph*)}]
\item For every $z\ne1$ in $G$ and $y\in Y$, the set $J=(\{1\}\times L)\cup\{(z,y)\}$ is an $L$-normal information set of $\Phi(\C)$.
\item Up to the order of its rows and columns, $M_f$ is the Fourier matrix of order $p$. In particular, $\C$ is additive.
\end{enumerate}
\end{proposition}
\begin{proof}
(a) $J$ has $s+1=m+s$ coordinates. Let $v=f_g+\lambda\uno$. The block of $1$ of $\Phi(v)$ is $\varphi(\lambda)$, and its values on $L$ determine $\lambda$ (Lemma~\ref{lem:gray}(a)). By \ref{F4} with the columns $z$ and $1$, $\sum_{g\in G}\zeta_k^{f(g,z)}=0$, as $f(g,1)=0$. The value $f(1,z)=0$ occurs among the $p$ values $f(g,z)$, $g\in G$. By Lemma~\ref{lem:balanced}(a), each value $up^{s-1}$, $u\in\Z_p$, occurs as often as $0$. These are $p$ distinct values, and there are only $p$ values in all. So $g\mapsto f(g,z)$ is a bijection from $G$ onto $p^{s-1}\Z_{p^s}$. Write $f(g,z)=u_gp^{s-1}$ with $u_g\in\Z_p$. By Lemma~\ref{lem:gray}(b), $\Phi(v)(z,y)=\varphi(\lambda+u_gp^{s-1})_y=\varphi(\lambda)_y+u_g$. Once $\lambda$ is known, this value determines $u_g$, and so $g$. Hence the restriction to $J$ is injective on $\Phi(\C)$, which has $p^{s+1}$ words. Finally $Y_J=L$ because $z\ne1$.

(b) By the proof of (a), every value of $f$ lies in $p^{s-1}\Z_{p^s}$. So the entries of $M_f$ are $p$th roots of unity, and $M_f$ is a cocyclic $\BH(p,p)$. For $p$ odd, $M_f$ is equivalent to the Fourier matrix $(\zeta_p^{uv})_{u,v\in\Z_p}$ \cite[Corollary~5.9]{EFO15}. For $p=2$, $M_f$ is dephased of order $2$, so it is the Fourier matrix of order $2$. In both cases, $\zeta_k^{f(g,z)}=a(g)b(z)\zeta_p^{\sigma(g)\tau(z)}$ for some bijections $\sigma,\tau\colon G\to\Z_p$ and some maps $a,b\colon G\to\langle\zeta_p\rangle$. As $f$ is normalized, the entries $(g,1)$, $(1,z)$ and $(1,1)$ of $M_f$ are $1$. Dividing the entry $(g,z)$ by the first two and multiplying it by the third gives $\zeta_k^{f(g,z)}=\zeta_p^{(\sigma(g)-\sigma(1))(\tau(z)-\tau(1))}$, that is, $f(g,z)=p^{s-1}(\sigma(g)-\sigma(1))(\tau(z)-\tau(1))$. So $M_f$ is the Fourier matrix with its rows and columns reordered by the bijections $g\mapsto\sigma(g)-\sigma(1)$ and $z\mapsto\tau(z)-\tau(1)$. Hence the rows $f_g$ are the multiples of the row $f_{g_1}$ with $\sigma(g_1)-\sigma(1)=1$. They form a subgroup, and $\C$ is additive by Proposition~\ref{prop:additive}.
\end{proof}

Part~(b) says that every cocyclic $\BH(p,p^s)$ is equivalent to the Fourier matrix of order $p$. Indeed, a map $f$ that satisfies \eqref{eq:cocycle} has $f(1,h)=f(g,1)=f(1,1)$, so $f-f(1,1)$ is a normalized cocycle, and $M_{f-f(1,1)}=\zeta_k^{-f(1,1)}M_f$. For $s=1$ this is \cite[Corollary~5.9]{EFO15}. By (b), for $n=p$ Theorem~\ref{thm:additive} below also applies. Its information set is one of those of part~(a), with $y=0$. Part~(a) allows any $y\in Y$, and this freedom matters for decoding (Example~\ref{ex:z9-dec}).

\begin{theorem}\label{thm:additive}
Let $\C$ be additive, and write $F_H=\bigoplus_{j=1}^\nu\langle a_j\rangle$ with $a_j$ of order $p^{\epsilon_j}\ge p$. For each $j$ there is exactly one $z_j\in G$ with $a_j(z_j)=p^{s-\epsilon_j}$ and $a_i(z_j)=0$ for $i\ne j$. Then
\[
J=(\{1\}\times L)\ \cup\ \bigcup_{j=1}^\nu\bigl(\{z_j\}\times L_{\epsilon_j}\bigr),\qquad L_\epsilon=\{{\bf 0}\}\cup\{e_i:\ s-\epsilon\le i\le s-2\},
\]
is an $L$-normal information set of $\Phi(\C)$. In particular $n=p^m$ with $m=\sum_j\epsilon_j$, and $\Phi(\C)$ is systematic.
\end{theorem}
\begin{proof}
By Proposition~\ref{prop:additive}, $F_H$ is a subgroup of $\Z_{p^s}^n$. By \ref{F1} it has order $n$. Its exponent divides $p^s$, so it is an abelian $p$-group, and a direct sum of cyclic groups of orders $p^{\epsilon_j}$ with $1\le\epsilon_j\le s$. So $n=p^m$ with $m=\sum_j\epsilon_j$. The map $\chi_j\colon F_H\to\Z_{p^s}$, $\sum_ic_ia_i\mapsto c_jp^{s-\epsilon_j}$, is well defined, because $c_j$ is determined modulo $p^{\epsilon_j}$ and $p^{\epsilon_j}p^{s-\epsilon_j}=0$ in $\Z_{p^s}$. It is a homomorphism. By Proposition~\ref{prop:additive}(b), the map $\beta$ that sends $z\in G$ to the homomorphism $a\mapsto a(z)$ is a bijection from $G$ onto $\Hom(F_H,\Z_{p^s})$. So there is $z_j\in G$ with $\beta(z_j)=\chi_j$, that is, $f(g,z_j)=\chi_j(f_g)$ for all $g\in G$. In particular $a_i(z_j)=\chi_j(a_i)$, which is $p^{s-\epsilon_j}$ for $i=j$ and $0$ for $i\ne j$, and $f(g,z_j)=c_jp^{s-\epsilon_j}$ whenever $f_g=\sum_ic_ia_i$. Conversely, if $z\in G$ has these values on the $a_i$, then $\beta(z)$ and $\chi_j$ agree on the generators $a_i$, so $\beta(z)=\chi_j$, and $z=z_j$ because $\beta$ is injective. The $z_j$ are distinct, because the $\chi_j$ are distinct. They differ from $1$, because $\beta(1)=0$, as the rows vanish at $1$, and the $\chi_j$ are nonzero.

The set $J$ has $s+\sum_j\epsilon_j=s+m$ coordinates: $|L|=s$ and $|L_{\epsilon}|=\epsilon$. As $|\Phi(\C)|=p^{s+m}$, it suffices to show that the restriction to $J$ is injective on $\Phi(\C)$. Let $v=f_g+\lambda\uno$ with $f_g=\sum_ic_ia_i$. The block of $1$ of $\Phi(v)$ is $\varphi(\lambda)$, because $f_g(1)=0$. By Lemma~\ref{lem:gray}(a) its values on $L$ determine $\lambda$. The block of $z_j$ is $\varphi(u)$ with $u=\lambda+c_jp^{s-\epsilon_j}$. Write $u=\sum_iu_ip^i$. We have $\varphi(u)_0=u_{s-1}$ and $\varphi(u)_{e_i}=u_{s-1}+u_i$. So the values on $L_{\epsilon_j}$ determine the digits $u_i$ for $s-\epsilon_j\le i\le s-1$, that is, $\lfloor u/p^{s-\epsilon_j}\rfloor$. Adding $c_jp^{s-\epsilon_j}$ to $\lambda$ does not change its lower $s-\epsilon_j$ digits and adds $c_j$ to $\lfloor\lambda/p^{s-\epsilon_j}\rfloor$ modulo $p^{\epsilon_j}$. So $c_j\equiv\lfloor u/p^{s-\epsilon_j}\rfloor-\lfloor\lambda/p^{s-\epsilon_j}\rfloor\pmod{p^{\epsilon_j}}$ is determined. Hence $\lambda$ and every $c_j$ modulo $p^{\epsilon_j}$ are determined by $\Phi(v)|_J$, and so is $v=\sum_jc_ja_j+\lambda\uno$. Finally $Y_J=L$, because the $z_j$ differ from $1$.
\end{proof}

Theorem~\ref{thm:additive} is a special case of \cite[Theorem~6]{TMV22}, which gives an information set for every $\Z_{p^s}$-linear code from a generator matrix in standard form. Here $J$ is read directly from the cocycle, and it is $L$-normal.

\begin{theorem}\label{thm:product}
Let $f_1$ and $f_2$ be orthogonal cocycles of groups $G_1$ and $G_2$ of orders $p^{m_1}$ and $p^{m_2}$, with values in $\Z_{p^s}$. Let $G=G_1\times G_2$ and $f((g_1,g_2),(h_1,h_2))=f_1(g_1,h_1)+f_2(g_2,h_2)$. Then $f$ is an orthogonal cocycle. Let $J_i$ be an $L$-normal information set of $\Phi(\C_{f_i})$ for $i=1,2$. Then
\[
J=\{((z_1,1),y):\ (z_1,y)\in J_1\}\ \cup\ \{((1,z_2),y):\ (z_2,y)\in J_2\}
\]
is an $L$-normal information set of $\Phi(\C_f)$.
\end{theorem}
\begin{proof}
The map $f$ is normalized, and it satisfies \eqref{eq:cocycle} because $f_1$ and $f_2$ do. With the elements of $G$ in lexicographic order, $M_f=M_{f_1}\otimes M_{f_2}$, because $\zeta^{f((g_1,g_2),(h_1,h_2))}=\zeta^{f_1(g_1,h_1)}\zeta^{f_2(g_2,h_2)}$ with $\zeta=\zeta_{p^s}$. So $M_fM_f^*=(M_{f_1}M_{f_1}^*)\otimes(M_{f_2}M_{f_2}^*)=p^{m_1+m_2}I$, and $f$ is orthogonal. Its code has $p^s\cdot p^{m_1+m_2}$ words by \ref{F1}. Here $Y_{J_1}=Y_{J_2}=L$, and $|L|=s$. A coordinate $((z_1,1),y)$ of the first part equals a coordinate $((1,z_2),y')$ of the second part if and only if $z_1=1$, $z_2=1$ and $y=y'$, and then $y\in L$. So the two parts meet in the $s$ coordinates $((1,1),y)$, $y\in L$, and $|J|=(m_1+s)+(m_2+s)-s=m_1+m_2+s$. It remains to show that the restriction to $J$ is injective on $\Phi(\C_f)$.

Let $v=f_{(g_1,g_2)}+\lambda\uno\in\C_f$. For $z_1\in G_1$,
\[
v(z_1,1)=f_1(g_1,z_1)+f_2(g_2,1)+\lambda=f_1(g_1,z_1)+\lambda=v_1(z_1),\qquad v_1=f_{1,g_1}+\lambda\uno\in\C_{f_1},
\]
because $f_2(g_2,1)=0$. Here $f_{i,g_i}$ is the row of $g_i$ for $f_i$. So $\Phi(v)((z_1,1),y)=\Phi(v_1)(z_1,y)$. In the same way $\Phi(v)((1,z_2),y)=\Phi(v_2)(z_2,y)$ with $v_2=f_{2,g_2}+\lambda\uno\in\C_{f_2}$. Let $v'=f_{(g'_1,g'_2)}+\lambda'\uno\in\C_f$ be such that $\Phi(v')$ agrees with $\Phi(v)$ on $J$, and define $v'_1$ and $v'_2$ in the same way. Then $\Phi(v_1)$ and $\Phi(v'_1)$ agree on $J_1$. As $J_1$ is an information set and $\Phi$ is injective (Lemma~\ref{lem:gray}(a)), $v_1=v'_1$, and $(g_1,\lambda)=(g'_1,\lambda')$ by \ref{F1}. In the same way $g_2=g'_2$. So $v=v'$. Finally, the coordinates of $J$ in the block of $(1,1)$ are the $((1,1),y)$ with $y\in L$, so $Y_J=L$.
\end{proof}

For the product $f$ of Theorem~\ref{thm:product}, let $R_f$ and $R_{f_i}$ be the sets $R$ of Lemma~\ref{lem:kernel} for $f$ and for $f_i$. Then $R_f=R_{f_1}\times R_{f_2}$. Indeed, let $g=(g_1,g_2)$. As $\C_f$ contains the multiples of $\uno$ and the rows vanish at $1$, $g\in R_f$ if and only if $f_g+f_h$ is a row for every $h$. For $h=(h_1,h_2)$, $f_g+f_h$ is the map $(z_1,z_2)\mapsto a(z_1)+b(z_2)$ with $a=f_{1,g_1}+f_{1,h_1}$ and $b=f_{2,g_2}+f_{2,h_2}$, where $f_{i,g_i}$ is the row of $g_i$ for $f_i$. Taking $z_2=1$ and then $z_1=1$, it is a row $f_u$, $u=(u_1,u_2)$, if and only if $a=f_{1,u_1}$ and $b=f_{2,u_2}$. As $h_1$ and $h_2$ vary independently, $g\in R_f$ if and only if $g_1\in R_{f_1}$ and $g_2\in R_{f_2}$. By Lemma~\ref{lem:kernel}, $|\ker(\C_f)|=p^s|R_{f_1}||R_{f_2}|$, and $\C_f$ is additive if and only if $\C_{f_1}$ and $\C_{f_2}$ are. So let $\C_{f_1}$ be non-additive, with an $L$-normal information set. Applying Theorem~\ref{thm:product} repeatedly, with $f_2=f_1$, gives non-additive BHFP codes of lengths $p^{\kappa m_1}$, $\kappa\ge1$, with systematic Gray images. Their kernels have $p^s|R_{f_1}|^\kappa$ words, a fraction $(|R_{f_1}|/p^{m_1})^\kappa$ of the code, which tends to $0$ as $\kappa$ grows. The code of Example~\ref{ex:bh84} is such a code (Proposition~\ref{prop:exJ}). Computer searches gave such codes also for $p=3$ and $p=5$. For $p=3$, all the $18$ orthogonal cocycles of $\Z_9$ with values in $\Z_3$ give such codes, with $|R|=3$. One of them is $\partial\phi$, as in Section~\ref{sec:nonsys}, with $\phi(3i+j)=ij$ for $i,j\in\{0,1,2\}$. For $p=5$, $28$ of the $29$ orthogonal cocycles of $\Z_5^2$ with values in $\Z_5$ that a local search found give such codes, all with $|R|=5$. The other one has $R$ trivial and no $L$-normal information set, so its code is not systematic, by Lemma~\ref{lem:move}(b).
The programs are in the repository of the Data and code availability statement.

\subsection{Codes that are not systematic}\label{sec:nonsys}
The condition $n=p^m$ is not sufficient.
For a map $\phi\colon G\to\Z_k$ with $\phi(1)=0$, let $\partial\phi(g,h)=\phi(g)+\phi(h)-\phi(gh)$. Both sides of \eqref{eq:cocycle} equal $\phi(g)+\phi(h)+\phi(l)-\phi(ghl)$, so $\partial\phi$ is a normalized cocycle.

\begin{example}\label{ex:nonsysodd}
Let $p\in\{5,7\}$, $G=\Z_p^2$ and $f=\partial\phi_p$,
with $\phi_p(g)=g_1^{p-1}+g_1g_2^{p-2}\in\F_p$ for $g=(g_1,g_2)$, so that $k=p$ and $s=1$. Then $\phi_p(0,g_2)=0$, $\phi_p(g_1,0)=1$ for $g_1\ne0$, and $\phi_p(g)=1+g_1/g_2$ if $g_1g_2\ne0$, because $g_1^{p-1}=1$ and $g_2^{p-2}=g_2^{-1}$. So $\phi_p$ is constant on each line through $0$, with $0$ removed, and it takes each value $b\ne0$ on exactly one line. By \cite[Theorem~2.2]{Kan}, with $q=p$ and $N=1$ in the notation there, each map $h\mapsto\phi_p(h+z)-\phi_p(h)$ with $z\ne0$ takes every value of $\F_p$ exactly $p$ times. For $g\ne g'$, let $l=g'+h$ and $z=g-g'$. Then $f(g,h)-f(g',h)=\phi_p(g)-\phi_p(g')+\phi_p(l)-\phi_p(l+z)$, so $\sum_h\zeta_p^{f(g,h)-f(g',h)}=\zeta_p^{\phi_p(g)-\phi_p(g')}\,p\,(1+\zeta_p+\dots+\zeta_p^{p-1})=0$. So $M_f\in\BH(p^2,p)$. This is a case of \cite[Theorem~2]{AEF24}. As $s=1$, $\Phi(\C)=\C$, and an information set has $m+s=3$ coordinates (Proposition~\ref{prop:necessary}). By Lemma~\ref{lem:move}(b), if $\C$ is systematic, some information set contains the coordinate $(0,0)$. We checked by computer that none of the $\binom{p^2-1}{2}$ such sets of $3$ coordinates, $276$ for $p=5$ and $1128$ for $p=7$, is an information set. So $\C$ is not systematic, although $n=p^2$.
\end{example}

For $p=3$, $\phi_3(g)=g_1^2+g_1g_2$ is a quadratic form, so $f$ is bilinear, $f_g+f_h=f_{g+h}$, and $\C$ is additive by Proposition~\ref{prop:additive}. For $p=2$, Example~\ref{ex:nonsys32} gives a code of length $32$ over $\Z_4$ whose Gray image is not systematic.

For $s\ge2$, a systematic Gray image need not have an $L$-normal information set.

\begin{example}\label{ex:nonnormal}
Let $p^s=4$ and $G=\Z_4^2\times\Z_2$. Write $g=(g_1,g_2,g_3)\in G$ with $0\le g_1,g_2\le3$ and $0\le g_3\le1$, order $G$ by $i=8g_1+2g_2+g_3$, and let
\[
f(g,h)=2g_1h_2+\partial\phi(g,h)\in\Z_4,\qquad\bigl(\phi(g_1,g_2,g_3)\bigr)=\begin{pmatrix}
0&0&0&0&1&3&1&3\\
0&0&1&2&1&1&3&0\\
1&3&1&1&3&3&3&1\\
0&2&0&3&0&2&3&0
\end{pmatrix},
\]
with rows $g_1=0,\dots,3$ and columns $(g_2,g_3)$ in lexicographic order. The map $2g_1h_2$ is bilinear, so $f$ is a normalized cocycle. We checked by computer that $f$ is orthogonal, that $R$ is trivial, and that the positions $1$, $3$, $6$, $8$, $42$, $44$ and $45$ of $\Phi(\C)$, numbered as in Section~\ref{sec:examples}, form an information set. But none of the $\binom{62}{5}=6{,}471{,}002$ sets of $7$ positions that contain the block of $1$, that is, the positions $1$ and $2$, is an information set. As $L=Y$ for $p^s=4$, $\Phi(\C)$ has no $L$-normal information set. This code and a second one with the same properties are in the file \nolinkurl{results/nonnormal_k4_Z4Z4Z2_777.txt} of the repository.
\end{example}

\subsection{The examples}\label{sec:ex-info}

\begin{example}[Example~\ref{ex:z9}, continued]\label{ex:z9-info}
Here $n=p=3$. By Proposition~\ref{prop:mone}(a), we may take
\[
J=\{(1,0),\,(1,1),\,(\omega,2)\},
\]
that is, the positions $1$, $2$ and $6$. Example~\ref{ex:z9-dec} shows why we take $y=2$.
\end{example}

\begin{example}[Example~\ref{ex:z2z4}, continued]\label{ex:z2z4-info}
Here $\epsilon_1=1$ and $\epsilon_2=2$. As $a_1(h)=2h_1$ and $a_2(h)=h_2$, Theorem~\ref{thm:additive} gives $z_1=(1,0)$ and $z_2=(0,1)$. As $L_{\epsilon_1}=\{0\}$ and $L_{\epsilon_2}=\{0,1\}$, the information set is
\[
J=\bigl\{((0,0),0),\ ((0,0),1),\ ((0,1),0),\ ((0,1),1),\ ((1,0),0)\bigr\},
\]
that is, the positions $1$, $2$, $3$, $4$ and $9$.
\end{example}

The code of Example~\ref{ex:bh84} is not additive, and $n=8=2^3$. Theorem~\ref{thm:additive} does not apply, but the following set is an information set.

\begin{proposition}\label{prop:exJ}
For the code of Example~\ref{ex:bh84}, the set
\[
J=\{(1,0),\,(1,1),\,(\xi,0),\,(\xi,1),\,(\xi^4,0)\},
\]
that is, the set of positions $\{1,2,3,4,9\}$, is an $L$-normal information set of $\Phi(\C)$.
\end{proposition}
\begin{proof}
$J$ has $5=m+s$ coordinates, and $|\Phi(\C)|=32=2^5$. So it suffices to show that every $v\in\C$ is determined by $\Phi(v)|_J$. Write $v=f_{\xi^u}+\lambda\uno$. By Lemma~\ref{lem:gray}(a), the values of $\Phi(v)$ on the block of $1$ give $v(1)$, and those on the block of $\xi$ give $v(\xi)$. As $f_{\xi^u}(1)=0$, we get $\lambda=v(1)$ and $v(\xi)-v(1)=f(\xi^u,\xi)$. In the column of $\xi$ of the matrix of Example~\ref{ex:bh84}, each value of $\Z_4$ appears in exactly two rows $u\ne u'$, and then $f(\xi^{u'},\xi^4)=f(\xi^u,\xi^4)+2$. Now $v(\xi^4)=\lambda+f(\xi^u,\xi^4)$, and $\Phi(v)(\xi^4,0)=\varphi(v(\xi^4))_0$. By Lemma~\ref{lem:gray}(b), $\varphi(b+2)_0=\varphi(b)_0+1$. So, once $\lambda$ is known, $\Phi(v)(\xi^4,0)$ tells $u$ from $u'$. Finally $Y_J=\{0,1\}=L$.
\end{proof}

\section{Systematic encoding}\label{sec:enc}
Torres-Mart\'in and Villanueva encode with a generator matrix in standard form, corrected by a map $\sigma$ \cite{TMV22}. A BHFP code has no generator matrix in general. We encode with the cocycle instead. For any information set $J$, the encoding $\enc_J$ can be stored as a table of the $p^sn$ labels $(\lambda,g)$ indexed by $\Phi(f_g+\lambda\uno)|_J$. For the sets of Section~\ref{sec:explicit}, Algorithm~\ref{alg:enc} needs no such table. For additive codes it uses $\nu\le m$ rows, and for products the encodings of the factors. It needs an $L$-normal information set. Differences of elements of $\Z_p$ are taken modulo $p$, and an element of $\Z_p$ used as a digit is its representative in $\{0,\dots,p-1\}$.

\begin{algorithm}[Systematic encoding]\label{alg:enc}
Input: an $L$-normal information set $J$ of $\Phi(\C)$, and a message $\mathbf m\in\Z_p^J$. Output: the codeword $\enc_J(\mathbf m)$, that is, the $x\in\Phi(\C)$ with $x|_J=\mathbf m$.
\begin{enumerate}[label=\arabic*.]
\item \emph{Gray inverse on the block of the identity.} Let $\lambda\in\Z_{p^s}$ have the digits $\lambda_{s-1}=\mathbf m(1,0)$ and $\lambda_i=\mathbf m(1,e_i)-\mathbf m(1,0)$ modulo $p$, $0\le i\le s-2$.
\item \emph{Pre-adjustment.} Find the $g\in G$ with $\varphi(f(g,z)+\lambda)_y=\mathbf m(z,y)$ for every $(z,y)\in J$ with $z\ne1$.
\begin{itemize}
\item For the set $J$ of Proposition~\ref{prop:mone}(a), with $J\setminus(\{1\}\times L)=\{(z,y)\}$: let $u=\mathbf m(z,y)-\varphi(\lambda)_y$ modulo $p$. Then $g$ is the element with $f(g,z)=up^{s-1}$.
\item For the set $J$ of Theorem~\ref{thm:additive}, for $j=1,\dots,\nu$: let $u_{j,s-1}=\mathbf m(z_j,0)$, let $u_{j,i}=\mathbf m(z_j,e_i)-\mathbf m(z_j,0)$ modulo $p$ for $s-\epsilon_j\le i\le s-2$, and let
\[
c_j=\sum_{i=s-\epsilon_j}^{s-1}u_{j,i}\,p^{\,i-s+\epsilon_j}-\Bigl\lfloor\frac{\lambda}{p^{s-\epsilon_j}}\Bigr\rfloor\quad\text{modulo }p^{\epsilon_j}.
\]
Then $f_g=\sum_jc_ja_j$.
\item For the set $J$ of Theorem~\ref{thm:product}: Step~1 only uses the block of the identity, and $Y_J=Y_{J_1}=Y_{J_2}$. So Step~1 gives the same $\lambda$ for $J$, $J_1$ and $J_2$, and it is run once. Run Step~2 for $J_1$, with the values $\mathbf m((z_1,1),y)$, and for $J_2$, with the values $\mathbf m((1,z_2),y)$. This gives $g_1$ and $g_2$, and $g=(g_1,g_2)$.
\item For any $L$-normal $J$: read $g$ from a table indexed by $\lambda$ and by the restriction of $\mathbf m$ to $J\setminus(\{1\}\times L)$.
\end{itemize}
\item \emph{Encoding.} Return $\Phi(f_g+\lambda\uno)$. For the set of Theorem~\ref{thm:additive} this is $\Phi(\sum_jc_ja_j+\lambda\uno)$. For that of Theorem~\ref{thm:product} it is $\Phi(v)$ with $v(z_1,z_2)=f_1(g_1,z_1)+f_2(g_2,z_2)+\lambda$.
\end{enumerate}
\end{algorithm}

We check that the algorithm returns $\enc_J(\mathbf m)$. As $J$ is an information set, there is exactly one codeword $x$ with $x|_J=\mathbf m$. Write $x=\Phi(f_h+\mu\uno)$. As $f(h,1)=0$, the block of $1$ of $x$ is $\varphi(\mu)$. As $Y_J=L$, this gives $\mu_{s-1}=\varphi(\mu)_0=\mathbf m(1,0)$ and $\mu_{s-1}+\mu_i=\varphi(\mu)_{e_i}=\mathbf m(1,e_i)$. So $\mu=\lambda$, and $h$ satisfies the condition of Step~2. Conversely, let $g$ satisfy it. Then $\Phi(f_g+\lambda\uno)$ agrees with $x$ on $J$. The restriction to $J$ is injective on $\Phi(\C)$, so $\Phi(f_g+\lambda\uno)=x$, and $g=h$ by \ref{F1}. So Step~2 has exactly one solution, and Step~3 returns $x$. For the set of Proposition~\ref{prop:mone}(a), its proof shows that $g\mapsto f(g,z)$ is a bijection onto $p^{s-1}\Z_{p^s}$, and that $\Phi(f_g+\lambda\uno)(z,y)=\varphi(\lambda)_y+u$ when $f(g,z)=up^{s-1}$. The formula for $c_j$ is the computation in the proof of Theorem~\ref{thm:additive}: the values of $x$ on $\{z_j\}\times L_{\epsilon_j}$ give the digits $u_{j,i}$, $s-\epsilon_j\le i\le s-1$, of $u_j=\lambda+c_jp^{s-\epsilon_j}$. For products, the proof of Theorem~\ref{thm:product} shows that these values of $\mathbf m$ are those of the codewords of the factors with the labels $(\lambda,g_1)$ and $(\lambda,g_2)$. In the language of \cite{TMV22}, Steps~1 and~2 form the pre-adjustment $\sigma\colon\mathbf m\mapsto(\lambda,g)$.

\emph{Cost.} Step~1 makes $s-1$ subtractions modulo $p$. Step~3 writes the $N$ symbols of $\Phi(f_g+\lambda\uno)$ from the row $f_g$, with $O(s)$ operations on digits each. The row $f_g$ is read from the cocycle, or computed from generators of $(\C,\star)$: each product $x\star v=x+\pi_x(v)$ costs $O(n)$ operations, and $f_g=x-x(1)\uno$ for the word $x$ with $\gamma(x)=g$. Step~2 is one look-up in a table of $p$ entries, the inverse of the column of $z$, for the set of Proposition~\ref{prop:mone}(a), and $O(\nu s)$ operations on digits for the set of Theorem~\ref{thm:additive}. For a product it costs the sum of the costs for the factors. So for the product of $\kappa$ copies of a cocycle of a group of order $n_0$, a table of $p^sn_0$ labels for the factor serves for all the factors, while a table for the product has $p^sn_0^\kappa$ entries.

\subsection{The examples}\label{sec:ex-enc}
For $p^s=4$, $\varphi^{-1}$ maps $00,01,11,10$ to $0,1,2,3$.

\begin{example}[Example~\ref{ex:z9}, continued]\label{ex:z9-enc}
Let $\mathbf m=(m_1,m_2,m_3)$ be the values on the positions $1$, $2$ and $6$ of the set $J$ of Example~\ref{ex:z9-info}. Step~1 gives $\lambda=\lambda_0+3\lambda_1$ with $\lambda_1=m_1$ and $\lambda_0=m_2-m_1$. In Step~2, $g=\omega^i$ with $f(\omega^i,\omega)=3i$, and $\varphi(\lambda+3i)_2=\varphi(\lambda)_2+i$ by Lemma~\ref{lem:gray}(b). So $i=m_3-\lambda_1-2\lambda_0$ modulo $3$. For $\mathbf m=(2,0,0)$ we get $\lambda=7$ and $i=2$, and Step~3 returns
\[
x=\Phi(f_{\omega^2}+7\uno)=\Phi(7,4,1)=(2,0,1,\,1,2,0,\,0,1,2).
\]
\end{example}

\begin{example}[Example~\ref{ex:z2z4}, continued]\label{ex:enc}
Let $\mathbf m=(m_1,\dots,m_5)$ be the values on the positions $1$, $2$, $3$, $4$ and $9$ of the set $J$ of Example~\ref{ex:z2z4-info}. Step~1 gives $\lambda=\varphi^{-1}(m_1,m_2)$. Step~2 gives $c_2=\varphi^{-1}(m_3,m_4)-\lambda$ and $c_1=m_5-m_1$ modulo $2$. Step~3 returns $\Phi(v)$, where $v(h)=2c_1h_1+c_2h_2+\lambda$. For $\mathbf m=(1,0,1,1,0)$ we get $\lambda=3$, $c_2=2-3=3$ and $c_1=1$. Then Step~3 returns
\[
\Phi(3,2,1,0,1,0,3,2)=(1,0,\,1,1,\,0,1,\,0,0,\,0,1,\,0,0,\,1,0,\,1,1).
\]
\end{example}

\begin{example}[Example~\ref{ex:bh84}, continued]\label{ex:bh84-enc}
Let $\mathbf m=(m_1,\dots,m_5)$ be the values on the positions $1,2,3,4,9$ of the set $J$ of Proposition~\ref{prop:exJ}. Its proof makes Step~2 of Algorithm~\ref{alg:enc} explicit. Step~1 gives $\lambda=\varphi^{-1}(m_1,m_2)$. In Step~2, $f(\xi^u,\xi)=\varphi^{-1}(m_3,m_4)-\lambda$ gives two values of $u$, and $\varphi(\lambda+f(\xi^u,\xi^4))_0=m_5$ chooses one. For $\mathbf m=(1,0,1,1,0)$, $\lambda=3$ and $f(\xi^u,\xi)=2-3=3$, so $u\in\{2,5\}$. As $\varphi(3+0)_0=1$ and $\varphi(3+2)_0=0=m_5$, $u=5$, and
\[
x=\enc_J(\mathbf m)=\Phi(3,2,2,1,1,0,0,3)=(1,0,1,1,1,1,0,1,0,1,0,0,0,0,1,0).
\]
\end{example}

\section{Permutations for decoding}\label{sec:dec}

Permutation decoding needs maps that fix the code. The propelinear structure gives two kinds: the permutations $\pi_x$, and the isometries $v\mapsto x\star v$. Section~\ref{sec:kernel} determines which $\pi_x$ fix $\C$, and Section~\ref{sec:iso} which isometries pass to the Gray image. Both give maps of the form $\psi(w)=c+w\circ P$ on $\Phi(\C)$, with an explicit permutation $P$. The permutation $P$ moves the errors (Proposition~\ref{prop:pd}). The translation by $c$ is needed because $\Phi(\C)$ is not linear in general. Section~\ref{sec:decalg} uses these maps as trials.

\subsection{Permutations from the kernel}\label{sec:kernel}

\begin{proposition}\label{prop:paut}
Let $x\in\C$. Then $\pi_x\in\PAut(\C)$ if and only if $x\in\ker(\C)$.
\end{proposition}
For binary propelinear codes this is \cite[Lemma~5.1]{BMRS12} (see also \cite[Proposition~3]{BBR21}). We include the short proof over $\Z_k$.
\begin{proof}
By \ref{F3}, $x\star\C=\C$, that is, $x+\pi_x(\C)=\C$. If $\pi_x(\C)=\C$, this gives $x+\C=\C$, so $x\in\ker(\C)$. Conversely, let $x+\C=\C$. The map $v\mapsto x+v$ is then a bijection of $\C$, so its inverse $v\mapsto -x+v$ maps $\C$ onto $\C$. From $x+\pi_x(\C)=\C$ we get $\pi_x(\C)=-x+\C=\C$.
\end{proof}

Here $\pi_x\in\PAut(\C)$ means that the permutation $z\mapsto\gamma(x)z$ of the coordinates lies in $\PAut(\C)$, that is, $\pi_x(\C)=\C$. Proposition~\ref{prop:paut} and Corollary~\ref{cor:R}(a) below hold for every $k$. For $g\in G$ let $\tilde\pi_g$ be the permutation that moves the blocks as $\pi_g$ moves the coordinates: $\tilde\pi_g(w)(z,y)=w(gz,y)$.

\begin{corollary}\label{cor:R}
Let $R=\{g\in G:\ f_g\in\ker(\C)\}$, as in Lemma~\ref{lem:kernel}.
\begin{enumerate}[label=\textup{(\alph*)}]
\item $R$ is a subgroup of $G$. The permutations $\pi_g$, $g\in R$, form a subgroup of $\PAut(\C)$ of order $|R|$. For $g\ne1$, $\pi_g$ fixes no coordinate.
\item For $v\in\Z_{p^s}^n$, $\Phi(\pi_g(v))=\tilde\pi_g(\Phi(v))$. Hence $\tilde\pi_g\in\PAut(\Phi(\C))$ if and only if $g\in R$.
\end{enumerate}
\end{corollary}
\begin{proof}
(a) $1\in R$ because $f_1=0$. Let $g,h\in R$. By Proposition~\ref{prop:paut} with $x=f_g$ and $x=f_h$, $\pi_g$ and $\pi_h$ lie in $\PAut(\C)$, and so does $\pi_g\circ\pi_h$. For every $v$ and $z$, $\pi_g(\pi_h(v))(z)=\pi_h(v)(gz)=v(hgz)=\pi_{hg}(v)(z)$. So $\pi_{hg}\in\PAut(\C)$, and Proposition~\ref{prop:paut} with $x=f_{hg}$ gives $hg\in R$. A nonempty subset of a finite group closed under products is a subgroup. The set $\{\pi_g:g\in R\}$ is then closed under composition, so it is a subgroup of $\PAut(\C)$. It has $|R|$ elements, because $gz\ne g'z$ for $g\ne g'$. For $g\ne1$, $gz\ne z$ for every $z$.

(b) $\Phi(\pi_g(v))(z,y)=\varphi(v(gz))_y=\Phi(v)(gz,y)=\tilde\pi_g(\Phi(v))(z,y)$. So $\tilde\pi_g(\Phi(\C))=\Phi(\pi_g(\C))$. As $\Phi$ is injective (Lemma~\ref{lem:gray}(a)), this equals $\Phi(\C)$ if and only if $\pi_g(\C)=\C$, that is, $g\in R$ by Proposition~\ref{prop:paut}.
\end{proof}

So the permutations of the propelinear structure that can serve in a classical PD-set, in $\C$ or block by block in $\Phi(\C)$, are those of the subgroup $R$. For non-additive codes $R$ is a proper subgroup, and it can be trivial (Examples~\ref{ex:nonnormal} and~\ref{ex:nonsys32}). But other maps of the propelinear structure, which are not permutations, can serve as trials. Section~\ref{sec:iso} determines them.

\subsection{Isometries that pass to the Gray image}\label{sec:iso}
By \ref{F3}, the map $\theta_x\colon v\mapsto x\star v$ preserves the Hamming distance and fixes $\C$. It is not a permutation, but Algorithm~\ref{alg:pd} accepts it as a trial if it passes to the Gray image, that is, if there is an isometry $\psi$ of $\Z_p^{G\times Y}$ with $\psi(\Phi(v))=\Phi(x\star v)$ for every $v\in\C$. Theorem~\ref{thm:trials} shows when this happens, and that $\psi$ is then affine.

For $s\ge2$ let
\[
E=2^{s-2}\Z_{2^s}\ \text{ if }p=2,\qquad E=p^{s-1}\Z_{p^s}\ \text{ if }p\text{ is odd},
\]
and for $s=1$ let $E=\Z_p$. So $|E|=4$ if $p=2$ and $s\ge2$, and $|E|=p$ otherwise. For $p^s=4$, $E=\Z_4$. For $a\in E$ let $Q_a$ be the permutation of $Y$ given by $Q_a(y)=y+a_{s-2}e_{s-2}$ if $p=2$ and $s\ge2$, and $Q_a=\id$ otherwise.

\begin{lemma}\label{lem:columns}
Let $s\ge2$ and $y\ne y'$ in $Y$. There is no permutation $\rho$ of $\Z_p$ with $\varphi(b)_{y'}=\rho(\varphi(b)_y)$ for all $b\in\Z_{p^s}$.
\end{lemma}
\begin{proof}
Suppose there is. Write $\bar b=(b_0,\dots,b_{s-2})$ and $\langle\bar b,y\rangle=\sum_ib_iy_i$. Take $\bar b=0$ and let $b_{s-1}=u$ run over $\Z_p$: we get $\rho(u)=u$. So $\langle\bar b,y'\rangle=\langle\bar b,y\rangle$ for every $\bar b$, with $b_{s-1}=0$. Taking $\bar b=e_i$ gives $y'_i=y_i$ for every $i$. So $y'=y$, a contradiction.
\end{proof}

\begin{proposition}\label{prop:E}
Let $s\ge2$ and $a\in\Z_{p^s}$. There is an isometry $\psi$ of $\Z_p^Y$ with $\psi(\varphi(b))=\varphi(a+b)$ for every $b\in\Z_{p^s}$ if and only if $a\in E$. In that case $\psi$ is unique, it is $\psi(w)=\varphi(a)+w\circ Q_a$, and
\begin{equation}\label{eq:pass}
\varphi(a+b)=\varphi(a)+\varphi(b)\circ Q_a\qquad(b\in\Z_{p^s}).
\end{equation}
\end{proposition}
\begin{proof}
\emph{Step 1: \eqref{eq:pass} holds for $a\in E$.} Let $a=cp^{s-1}$ with $c\in\Z_p$. Then $Q_a=\id$, and Lemma~\ref{lem:gray}(b) gives $\varphi(a+b)=\varphi(b)+c\uno$ and $\varphi(a)=\varphi(0)+c\uno=c\uno$. So $\varphi(a+b)=\varphi(a)+\varphi(b)$, which is \eqref{eq:pass}, and also \cite[Corollary~5]{BFV22}. This covers odd $p$, and $p=2$ with $a\in\{0,2^{s-1}\}$. Now let $p=2$ and $a=2^{s-2}$. Adding $a$ changes the digit $b_{s-2}$ to $b_{s-2}+1$ modulo $2$, with a carry $b_{s-2}$ into the digit $s-1$. So $(a+b)_{s-1}=b_{s-1}+b_{s-2}$ and $(a+b)_{s-2}=b_{s-2}+1$ modulo $2$, and the other digits do not change. Hence, modulo $2$,
\[
\varphi(a+b)_y=\varphi(b)_y+b_{s-2}+y_{s-2}=\varphi(b)_{y+e_{s-2}}+\varphi(a)_y,
\]
because $\varphi(b)_{y+e_{s-2}}=\varphi(b)_y+b_{s-2}$ and $\varphi(a)_y=y_{s-2}$ by the definition of $\varphi$. As $Q_a(y)=y+e_{s-2}$, this is \eqref{eq:pass}. Finally let $a=3\cdot2^{s-2}=2^{s-2}+2^{s-1}$. Then $Q_a=Q_{2^{s-2}}$, and by Lemma~\ref{lem:gray}(b) both sides of \eqref{eq:pass} are those for $2^{s-2}$ plus $\uno$.

\emph{Step 2: uniqueness.} Let $a\in E$ and let $\psi(w)_y=\rho_y(w(P(y)))$ be an isometry with $\psi(\varphi(b))=\varphi(a+b)$ for all $b$. By \eqref{eq:pass}, $\rho_y(\varphi(b)_{P(y)})=\varphi(a)_y+\varphi(b)_{Q_a(y)}$ for all $b$ and $y$. Fix $y$ and let $\rho'(u)=\rho_y(u)-\varphi(a)_y$. Then $\varphi(b)_{Q_a(y)}=\rho'(\varphi(b)_{P(y)})$ for all $b$. By Lemma~\ref{lem:columns}, $P(y)=Q_a(y)$. Then $\rho'(u)=u$ for every value $u=\varphi(b)_{Q_a(y)}$. Every $u\in\Z_p$ is such a value, as one sees by letting $b_{s-1}$ run over $\Z_p$. So $\rho_y(u)=u+\varphi(a)_y$, and $\psi(w)=\varphi(a)+w\circ Q_a$.

\emph{Step 3: necessity.} Let $E'$ be the set of the $a$ for which some isometry $\psi_a$ exists. It contains $0$, with $\psi_0=\id$. If $a,a'\in E'$, then $\psi_a\circ\psi_{a'}$ is an isometry, and $\psi_a(\psi_{a'}(\varphi(b)))=\psi_a(\varphi(a'+b))=\varphi(a+a'+b)$. So $a+a'\in E'$. A nonempty subset of a finite group closed under the operation is a subgroup. The subgroups of $\Z_{p^s}$ are the $p^j\Z_{p^s}$, $0\le j\le s$, and they form a chain. By Step~1, $E\subseteq E'$. If $p=2$ and $s=2$, then $E=\Z_4$ and $E'=E$. In the other cases $E'=E$ follows once we show that $p^{s-2}\notin E'$ for odd $p$, and that $2^{s-3}\notin E'$ for $p=2$ and $s\ge3$. Indeed, $E'$ is then a subgroup $p^j\Z_{p^s}$ that contains $E$ and not the next subgroup of the chain.

\emph{Case $p$ odd, $a=p^{s-2}$.} Adding $a$ changes the digit $s-2$ to $b_{s-2}+1$ modulo $p$, with a carry into the digit $s-1$ exactly when $b_{s-2}=p-1$. So
\[
\varphi(a+b)_y=\varphi(b)_y+y_{s-2}+[b_{s-2}=p-1],
\]
where $[\cdot]$ is $1$ if the condition holds and $0$ otherwise. Suppose that $\psi(w)_y=\rho_y(w(P(y)))$ works. Fix $y$ and let $z=P(y)$. If $\varphi(b)_z=\varphi(b')_z$, then $\varphi(a+b)_y=\rho_y(\varphi(b)_z)=\varphi(a+b')_y$. Let $b=0$. For $u\in\Z_p$ let $b'$ have digits $b'_{s-2}=u$, $b'_{s-1}=-uz_{s-2}$ modulo $p$, and $0$ otherwise. Then $\varphi(b')_z=-uz_{s-2}+uz_{s-2}=0=\varphi(b)_z$. Hence
\[
0=\varphi(a+b')_y-\varphi(a+b)_y=\varphi(b')_y+[u=p-1]-[0=p-1]=u(y_{s-2}-z_{s-2})+[u=p-1].
\]
With $u=1$, which differs from $p-1$ because $p\ge3$, we get $y_{s-2}=z_{s-2}$. Then $u=p-1$ gives $1=0$ in $\Z_p$, a contradiction.

\emph{Case $p=2$, $s\ge3$, $a=2^{s-3}$.} Adding $a$ changes the digit $s-3$ to $b_{s-3}+1$, with a carry $b_{s-3}$ into the digit $s-2$. That digit becomes $b_{s-2}+b_{s-3}$, with a carry $b_{s-3}b_{s-2}$ into the digit $s-1$. So, modulo $2$,
\[
\varphi(a+b)_y=\varphi(b)_y+y_{s-3}+b_{s-3}y_{s-2}+b_{s-3}b_{s-2}.
\]
Over $\Z_2$ every permutation is a translation, so $\psi(w)_y=w(P(y))+c_y$. If $\psi$ works, then $F(b)=\varphi(a+b)_y-\varphi(b)_{P(y)}$ equals the constant $c_y$ for every $b$. We view functions of $b$ as functions of the digit vector $(b_0,\dots,b_{s-1})\in\Z_2^s$. For such a function $F'$ let
\[
\Delta F'=F'(b)+F'(b+\epsilon_{s-3})+F'(b+\epsilon_{s-2})+F'(b+\epsilon_{s-3}+\epsilon_{s-2})
\]
at $b=0$, where $\epsilon_i$ is the $i$th unit vector of $\Z_2^s$. If $F'=\beta_0+\sum_i\beta_ib_i$, each $\beta_i$ appears an even number of times, so $\Delta F'=0$. The functions $\varphi(b)_y$, $\varphi(b)_{P(y)}$, $y_{s-3}$ and $b_{s-3}y_{s-2}$ have this form. For $F'=b_{s-3}b_{s-2}$ we get $\Delta F'=0+0+0+1=1$. So $\Delta F=1$, while a constant has $\Delta=0$. This contradiction ends the proof.
\end{proof}

For $s=1$, \eqref{eq:pass} holds trivially, because $\varphi$ is the identity and $Q_a=\id$.

\begin{theorem}\label{thm:trials}
Let $x\in\C$ with $\gamma(x)=g$. There is an isometry $\psi$ of $\Z_p^{G\times Y}$ with $\psi(\Phi(v))=\Phi(x\star v)$ for every $v\in\C$ if and only if every entry of $x$ lies in $E$. In that case $\psi$ is unique and it is the affine isometry
\[
\psi_x(w)=\Phi(x)+w\circ P_x,\qquad P_x(z,y)=(gz,\,Q_{x(z)}(y)).
\]
Moreover $\psi_x(\Phi(v))=\Phi(x\star v)$ for every $v\in\Z_{p^s}^n$, and $\psi_x$ fixes $\Phi(\C)$.
\end{theorem}
\begin{proof}
For $s=1$, $Y$ has one element, $\Phi$ is the identity, $E=\Z_p$ and $Q_a=\id$. Then Proposition~\ref{prop:E} holds trivially: an isometry of $\Z_p^Y$ is a permutation $\rho$ of $\Z_p$, and $\rho(b)=a+b$ for all $b$ says that $\rho$ is the translation by $a=\varphi(a)$. With this remark the proof below also covers $s=1$.

($\Leftarrow$) Let $v\in\Z_{p^s}^n$. The block $z$ of $\Phi(x\star v)$ is $\varphi(x(z)+v(gz))$, because $(x\star v)(z)=x(z)+v(gz)$. As $x(z)\in E$, \eqref{eq:pass} gives
\[
\Phi(x\star v)(z,y)=\varphi(x(z))_y+\varphi(v(gz))_{Q_{x(z)}(y)}=\Phi(x)(z,y)+\Phi(v)(P_x(z,y)).
\]
So $\Phi(x\star v)=\psi_x(\Phi(v))$. By \ref{F3}, $\{x\star v:\ v\in\C\}=\C$, so $\psi_x(\Phi(\C))=\Phi(\C)$.

($\Rightarrow$) Let $\psi(w)(o)=\rho_o(w(P(o)))$, and suppose $\psi(\Phi(v))=\Phi(x\star v)$ for all $v\in\C$. Fix $o=(z,y)$ and let $P(o)=(z',y')$. We first show that $z'=gz$. Suppose $z'\ne gz$. For $v=f_h+\lambda\uno$ let $b=f(h,z')+\lambda$ and $d_h=f(h,gz)-f(h,z')$. Then $v(gz)=b+d_h$ and $v(z')=b$, so the hypothesis at $o$ reads
\[
\varphi(x(z)+b+d_h)_y=\rho_o(\varphi(b)_{y'}).
\]
For fixed $h$, $b$ runs over $\Z_{p^s}$ as $\lambda$ does. The right side does not depend on $h$, so $\varphi(x(z)+b+d_h)_y=\varphi(x(z)+b+d_{h'})_y$ for all $b\in\Z_{p^s}$ and $h,h'\in G$. By \ref{F4} with the columns $gz\ne z'$, $\sum_h\zeta_k^{d_h}=0$. By Lemma~\ref{lem:balanced}(a), the value $d_{h_0}+p^{s-1}$ occurs among the $d_h$ as often as $d_{h_0}$, so there is $h_1$ with $d_{h_1}=d_{h_0}+p^{s-1}$. Taking $b=u-x(z)-d_{h_0}$ gives $\varphi(u)_y=\varphi(u+p^{s-1})_y$ for every $u$. But $\varphi(u+p^{s-1})_y=\varphi(u)_y+1$ by Lemma~\ref{lem:gray}(b), a contradiction. So $z'=gz$.

Hence $P$ maps the block of $z$ into the block of $gz$. As $P$ is a bijection and all blocks have $p^{s-1}$ coordinates, it maps the block of $z$ onto the block of $gz$. Write $P(z,y)=(gz,P_z(y))$, where $P_z$ is a permutation of $Y$. For $v=f_h+\lambda\uno$ and $b=v(gz)$, the hypothesis on the block of $z$ reads $\rho_{(z,y)}(\varphi(b)_{P_z(y)})=\varphi(x(z)+b)_y$. Here $b=f(h,gz)+\lambda$ runs over $\Z_{p^s}$. So $w\mapsto(\rho_{(z,y)}(w(P_z(y))))_{y\in Y}$ is an isometry of $\Z_p^Y$ that maps $\varphi(b)$ to $\varphi(x(z)+b)$ for every $b$. By Proposition~\ref{prop:E}, $x(z)\in E$, $P_z=Q_{x(z)}$ and $\rho_{(z,y)}(u)=u+\varphi(x(z))_y$. This holds for every $z$, so $\psi=\psi_x$.
\end{proof}

Let
\[
\C_E=\{x\in\C:\ x(z)\in E\text{ for all }z\},\qquad K=\{g\in G:\ f_g(z)\in E\text{ for all }z\}.
\]
For $s=1$, $E=\Z_p$, so $\C_E=\C$ and $K=G$. For the product $f$ of Theorem~\ref{thm:product}, $K_f=K_{f_1}\times K_{f_2}$, where $K_f$ and $K_{f_i}$ are the sets $K$ for $f$ and for $f_i$. Indeed, let $g=(g_1,g_2)$, so that $f_g(z_1,z_2)=f_{1,g_1}(z_1)+f_{2,g_2}(z_2)$. If the entries of $f_g$ lie in $E$, so do those of $f_{1,g_1}$ and $f_{2,g_2}$, which are its values at $z_2=1$ and at $z_1=1$. The converse holds because $E$ is a subgroup. So, for $s\ge2$, a product has $|K_{f_1}||K_{f_2}||E|$ trials $\psi_x$, by Corollary~\ref{cor:K}(a) below.

\begin{corollary}\label{cor:K}
Let $s\ge2$.
\begin{enumerate}[label=\textup{(\alph*)}]
\item $\C_E=\{f_g+\lambda\uno:\ g\in K,\ \lambda\in E\}$. It is a subgroup of $(\C,\star)$ of order $|K||E|$, and $K$ is a subgroup of $G$.
\item For $x,x'\in\C_E$, $\psi_x\circ\psi_{x'}=\psi_{x\star x'}$ and $P_{x\star x'}=P_{x'}\circ P_x$. The permutations $P_x$, $x\in\C_E$, form a group $\Pi_E$ of order $|K||E|/p$. We have $P_x=\id$ if and only if $x=\lambda\uno$ with $\lambda\in p^{s-1}\Z_{p^s}$. A permutation $P_x\ne\id$ fixes no coordinate.
\item $\Pi_E$ is transitive on the $N$ coordinates if and only if $p^s=4$. For $p^s=4$, $\Pi_E$ has order $2n$ and acts regularly.
\end{enumerate}
\end{corollary}
\begin{proof}
(a) Let $x=f_g+\lambda\uno$. As $f_g(1)=0$, $x(1)=\lambda$. So $x\in\C_E$ if and only if $\lambda\in E$ and $f_g=x-\lambda\uno$ has its entries in $E$, because $E$ is a subgroup. That is, $\lambda\in E$ and $g\in K$. By \ref{F1} these words are distinct, so $|\C_E|=|K||E|$. If $x,x'\in\C_E$, the entries of $x\star x'=x+\pi_x(x')$ are sums of entries of $x$ and $x'$, so they lie in $E$. As $x\star x'\in\C$ by \ref{F2}, $x\star x'\in\C_E$. A nonempty subset of the finite group $(\C,\star)$ closed under $\star$ is a subgroup. Now let $g,h\in K$, with $x=f_g$ and $x'=f_h$. By \ref{F2}, $\gamma(x\star x')=hg$ and $\gamma(x'\star x)=gh$. Both words lie in $\C_E$, so $hg,gh\in K$ by the first part. So $K$ is closed under products and is a subgroup of $G$.

(b) By \eqref{eq:compose}, $\psi_x\circ\psi_{x'}$ is an affine isometry. For $v\in\C$, $\psi_x(\psi_{x'}(\Phi(v)))=\psi_x(\Phi(x'\star v))=\Phi(x\star(x'\star v))=\Phi((x\star x')\star v)$, by Theorem~\ref{thm:trials} and the associativity of $\star$ \ref{F2}. As $x\star x'\in\C_E$ by (a), the uniqueness in Theorem~\ref{thm:trials} gives $\psi_x\circ\psi_{x'}=\psi_{x\star x'}$. Comparing the permutations in \eqref{eq:compose}, $P_{x\star x'}=P_{x'}\circ P_x$. So the set $\Pi_E$ is closed under composition, and it is a group. The map $x\mapsto P_x^{-1}$ is then a homomorphism from $(\C_E,\star)$ onto $\Pi_E$, because $P_{x\star x'}^{-1}=P_x^{-1}\circ P_{x'}^{-1}$. Now $P_x$ maps the block of $z$ onto the block of $\gamma(x)z$. So $P_x=\id$ forces $\gamma(x)=1$, that is, $x=\lambda\uno$ with $\lambda\in E$. Then $P_x(z,y)=(z,Q_\lambda(y))$. If $p$ is odd, $Q_\lambda=\id$ and $E=p^{s-1}\Z_{p^s}$. If $p=2$, $Q_\lambda=\id$ if and only if $\lambda_{s-2}=0$, that is, $\lambda\in2^{s-1}\Z_{2^s}$, as $\lambda\in E=2^{s-2}\Z_{2^s}$. So the kernel of the homomorphism is $\{\lambda\uno:\lambda\in p^{s-1}\Z_{p^s}\}$, which has $p$ elements, and $|\Pi_E|=|K||E|/p$. Finally, if $P_x(z,y)=(z,y)$, then $\gamma(x)z=z$, so $\gamma(x)=1$ and $x=\lambda\uno$. If $p$ is odd, $P_x=\id$. If $p=2$, $Q_\lambda(y)=y+\lambda_{s-2}e_{s-2}=y$ gives $\lambda_{s-2}=0$, so again $P_x=\id$.

(c) By (b), $\Pi_E$ acts without fixed points, so each orbit has $|\Pi_E|$ coordinates, and $\Pi_E$ is transitive if and only if $|\Pi_E|=N=np^{s-1}$. If $p$ is odd, $|\Pi_E|=|K|\le n<np^{s-1}$. If $p=2$, $|\Pi_E|=2|K|\le2n\le n2^{s-1}$, with equality if and only if $s=2$ and $K=G$. For $p^s=4$, $E=\Z_4$, so $K=G$ and $|\Pi_E|=2n=N$. Then $\Pi_E$ is transitive and fixed-point-free, that is, regular.
\end{proof}

For $s=1$, $Y$ has one element and $Q_a=\id$, so $P_x(z)=\gamma(x)z$ by Theorem~\ref{thm:trials}. So the $n$ permutations $P_{f_g}$, $g\in G$, are the maps $z\mapsto gz$, they act regularly on the $N=n$ coordinates, and $P_x=P_{f_{\gamma(x)}}$ for every $x\in\C_E=\C$. For $p^s=4$, $\Phi(\C)$ is a binary Hadamard full propelinear code \cite[Theorem~5 and Corollary~7 with $m=1$, and Remark~11]{ABE23}, and $\C_E=\C$. For $s\ge2$ and $p^s\ne4$, the trials of $\C_E$ move a coordinate $(z,y)$ only to coordinates $(z',y')$ with $y'\in\{y,y+e_{s-2}\}$ for $p=2$, and $y'=y$ for odd $p$. So other trials are needed in general, and \cite[Section~5]{ABE23} shows that the propelinear structure itself need not pass to the Gray image.

For $p^s=4$ the trials also reduce the search for information sets. Let $o_1=(1,0)$. If $J$ is an information set and $o\in J$, there is $x\in\C$ with $P_x(o)=o_1$, by Corollary~\ref{cor:K}(c). Then $P_x(J)$ is an information set that contains $o_1$, by Theorem~\ref{thm:trials} and Lemma~\ref{lem:move}(a). In the same way, if $J$ contains the block of some $z$, then $P_x(J)$, with $\gamma(x)=z^{-1}$, contains the block of $1$. So $\Phi(\C)$ has an $L$-normal information set if and only if some information set contains a whole block. For the two codes in Example~\ref{ex:nonnormal}, every information set meets each block in at most one coordinate.

The next example is the code of length $32$ announced in Section~\ref{sec:nonsys}.

\begin{example}\label{ex:nonsys32}
Let $G=\Z_4^2\times\Z_2$, so that $n=32$ and $m=5$. With $g$ written as in Example~\ref{ex:nonnormal}, let
\[
f(g,h)=-[g_2+h_2\ge4]-g_3h_3-g_1h_2+2g_1h_3+2g_2h_3+\partial\phi(g,h)\in\Z_4,
\]
where $[g_2+h_2\ge4]$ is $1$ if $g_2+h_2\ge4$ and $0$ otherwise, and $\phi$ is given, as there, by
\[
\bigl(\phi(g_1,g_2,g_3)\bigr)=\begin{pmatrix}
0&0&0&1&3&1&3&1\\
0&0&0&3&1&0&1&1\\
1&2&2&3&1&0&1&3\\
3&0&0&3&1&3&1&1
\end{pmatrix}.
\] The first two terms are minus the carries of $g_2+h_2$ in $\Z_4$ and of $g_3+h_3$ in $\Z_2$, and the next three are bilinear, so $f$ is a normalized cocycle. A local search found it. We checked by computer that $f$ is orthogonal, and that $R$ is trivial. Its table is in the file \nolinkurl{results/counterexample_k4_n32.txt} of the repository. We checked by computer that none of the $\binom{63}{6}=67{,}945{,}521$ sets of $7=m+s$ coordinates that contain $o_1$ is an information set of $\Phi(\C_f)$. So $\Phi(\C_f)$ is not systematic, although $n=2^5$.
\end{example}

\subsection{The decoding algorithm}\label{sec:decalg}
We now use the maps of Sections~\ref{sec:kernel} and~\ref{sec:iso} as trials in Algorithm~\ref{alg:pd}, with the information sets of Section~\ref{sec:info} and the encoding of Section~\ref{sec:enc}. By Theorem~\ref{thm:trials} and Corollary~\ref{cor:R}(b), the following affine isometries fix $\Phi(\C)$:
\begin{itemize}
\item $\psi_x(w)=\Phi(x)+w\circ P_x$, with $P_x(z,y)=\bigl(\gamma(x)z,\,Q_{x(z)}(y)\bigr)$, for $x\in\C_E$;
\item $\tilde\pi_g(w)=w\circ P$, with $P(z,y)=(gz,y)$, for $g\in R$.
\end{itemize}
So do their compositions, by \eqref{eq:compose}. Each of them has the form $\psi(w)=c+w\circ P$, and then $\psi^{-1}(w)=(w-c)\circ P^{-1}$. The classical PD-sets of \cite{BBFV,TMV22} use only permutations in $\PAut(\Phi(\C))$. Among the maps listed above, the permutations, those with $c=0$, are the $\tilde\pi_g$, $g\in R$.

\begin{algorithm}[Permutation decoding of $\Phi(\C)$]\label{alg:dec}
Input: a received word $r\in\Z_p^{G\times Y}$, an information set $J$ of $\Phi(\C)$, the packing radius $t$ of $\Phi(\C)$, and a list $S$ of maps $\psi(w)=c+w\circ P$ from the list above. For each $\psi\in S$, in order:
\begin{enumerate}[label=\arabic*.]
\item compute $r'=\psi(r)=c+r\circ P$;
\item compute $c'=\enc_J(r'|_J)$, with Algorithm~\ref{alg:enc} if $J$ is $L$-normal, and with a table otherwise;
\item if $d(r',c')\le t$, return $\psi^{-1}(c')=(c'-c)\circ P^{-1}$ and stop.
\end{enumerate}
If no trial succeeds, report a failure.
\end{algorithm}

This is Algorithm~\ref{alg:pd} with these trials. Let $r=x+e$ with $x\in\Phi(\C)$ and $\wt(e)\le t$. By Proposition~\ref{prop:pd}(a), every word that the algorithm returns is $x$, and the trial with $\psi$ succeeds if and only if $\supp(e)\cap P(J)=\emptyset$. By Proposition~\ref{prop:pd}(b), the algorithm corrects every error of weight at most $\min(\tau-1,t)$, where $\tau$ is the least size of a set of coordinates that meets every $P(J)$, $\psi\in S$. Each trial computes $r'$ and $d(r',c')$ with $O(N)$ operations on symbols, and one encoding. So the algorithm makes $O(|S|N)$ such operations, besides at most $|S|$ encodings. For $p^s=4$, and for $s=1$, the trials $\psi_x$ alone give the following bound.

\begin{proposition}\label{prop:z4radius}
Let $p^s=4$ or $s=1$, let $n=p^m$, and let $J$ be an information set of $\Phi(\C)$. With the $N$ trials $\psi_x$, $x=f_g+\lambda\uno$ with $g\in G$ and $0\le\lambda<p^{s-1}$, Algorithm~\ref{alg:pd} corrects every error of weight at most $\min(\lfloor(N-1)/(m+s)\rfloor,t)$.
\end{proposition}
\begin{proof}
First, the permutations $P_x$ of these $N$ words are distinct, and they act regularly on the $N$ coordinates. For $p^s=4$, $\Pi_E=\{P_x:x\in\C\}$ acts regularly on the $2n=N$ coordinates (Corollary~\ref{cor:K}(c)). By Corollary~\ref{cor:K}(b), $P_x=P_{x'}$ if and only if $x'=x\star\lambda\uno=x+\lambda\uno$ with $\lambda\in\{0,2\}$. So the $2n$ words $f_g+\lambda\uno$ with $\lambda\in\{0,1\}$ give each element of $\Pi_E$ once. For $s=1$, $\lambda=0$, and the $n$ permutations $P_{f_g}\colon z\mapsto gz$ act regularly on the $N=n$ coordinates, by the remark after Corollary~\ref{cor:K}.

Let $U$ be a set of coordinates that meets $P_x(J)$ for each of these $N$ words $x$. For $j\in J$ and $o\in U$ there is exactly one of these $P_x$ with $P_x(j)=o$. As $|J|=m+s$ (Proposition~\ref{prop:necessary}), at most $(m+s)|U|$ of them satisfy $P_x(J)\cap U\ne\emptyset$. All the $N$ of them satisfy it, so $(m+s)|U|\ge N$. Hence the number $\tau$ of Proposition~\ref{prop:pd}(b) satisfies $\tau\ge N/(m+s)$, that is, $\tau-1\ge\lceil N/(m+s)\rceil-1=\lfloor(N-1)/(m+s)\rfloor$. Proposition~\ref{prop:pd}(b) gives the claim.
\end{proof}

The proof only uses that the permutations $P_x$ of the trials act regularly on the coordinates. For the translation group of the generalized Reed--Muller codes, \cite[Proposition~1]{KMM06} gives the same bound. For $p^s=4$ and $n=8$ the bound is $\lfloor15/5\rfloor=3=t$. So for every BHFP code of length $8$ over $\Z_4$ whose Gray image is systematic, and for every information set, the $16$ trials correct every error of weight at most $t$. Example~\ref{ex:bh84-dec} shows such a code. For $p^s=4$ and $n\ge16$ the bound is smaller than $t$. For instance, for $n=16$ it is $\lfloor31/6\rfloor=5$, while $t=7$. As $2n-1\le4t+3$, the bound is at most $(4t+3)/(m+2)$, so the fraction of $t$ that it guarantees goes to $0$ as $m$ grows. Still, on products the trials do better than the permutations from the kernel. Let $f$ be the product of $\kappa\ge2$ copies of the cocycle of Example~\ref{ex:bh84}, and $J$ the information set of Theorem~\ref{thm:product}, from Proposition~\ref{prop:exJ}. Then $n=8^\kappa$, $m=3\kappa$, $t=\lfloor(8^\kappa-1)/2\rfloor>4^\kappa$, as $8^\kappa\ge4\cdot4^\kappa$, and $|R|=4^\kappa$, because $R_f$ is the product of the sets $R$ of the factors (Section~\ref{sec:explicit}), and $|R|=4$ in Example~\ref{ex:bh84-dec}. Let $o\in J$. The $|R|$ coordinates $P(o)$, for the permutations $P$ of the $\tilde\pi_g$, $g\in R$, meet every $P(J)$. So, by Proposition~\ref{prop:pd}(b), some error of weight at most $4^\kappa$ defeats all these permutations. The trials of Proposition~\ref{prop:z4radius} correct every error of weight at most $\min(\lfloor(2\cdot8^\kappa-1)/(3\kappa+2)\rfloor,t)$. For $\kappa\ge3$ this exceeds $4^\kappa$, because $2^{\kappa+1}\ge3\kappa+4$, so $2\cdot8^\kappa-1-(3\kappa+2)(4^\kappa+1)=4^\kappa(2^{\kappa+1}-3\kappa-2)-3\kappa-3\ge2\cdot4^\kappa-3\kappa-3>0$. For $\kappa=3$ it is $93$, against $64$. For $s\ge2$ and $p^s\ne4$ the trials $\psi_x$ do not act transitively on the coordinates (Corollary~\ref{cor:K}(c)), and the permutations $\tilde\pi_g$ do not help much.

\begin{proposition}\label{prop:limit}
Let $s\ge2$, let $J$ be an information set of $\Phi(\C)$, and let $S$ be a list of maps of the list above or of their compositions. Let $\tau$ be the least size of a set of coordinates that meets $P(J)$ for every $\psi(w)=c+w\circ P$ in $S$. Let $\langle K,R\rangle$ be the subgroup of $G$ generated by $K$ and $R$. Then $\tau\le|\langle K,R\rangle|$ if $p$ is odd, and $\tau\le2|\langle K,R\rangle|$ if $p=2$. In particular $\tau\le n$ if $p$ is odd, and $\tau\le2n$ if $p=2$.
\end{proposition}
\begin{proof}
By \eqref{eq:compose}, the permutation of a composition is the composition of the permutations.
The permutations of the maps of the list are the $P_x$ and the maps $(z,y)\mapsto(gz,y)$. Each of them maps every coordinate $(z,y)$ to a coordinate $(hz,y')$, where $h\in G$ depends only on the map: $h=\gamma(x)\in K$ for $P_x$, $x\in\C_E$, by Corollary~\ref{cor:K}(a), and $h=g\in R$ for the others. Here $y'=y$ if $p$ is odd, because then $Q_a=\id$ for every $a\in E$. And $y'\in\{y,\,y+e_{s-2}\}$ if $p=2$, by the definition of $Q_a$. A composition of such permutations has the same form, with $h\in\langle K,R\rangle$. Let $(z_0,y_0)\in J$. So $P(J)$ contains $P(z_0,y_0)$, which is some $(hz_0,y_0)$ for odd $p$, and some $(hz_0,y_0)$ or $(hz_0,y_0+e_{s-2})$ for $p=2$, with $h\in\langle K,R\rangle$. Hence, for odd $p$, the set $\{(hz_0,y_0):\ h\in\langle K,R\rangle\}$, of $|\langle K,R\rangle|$ coordinates, meets every $P(J)$. For $p=2$, the set $\{(hz_0,y_0),\,(hz_0,y_0+e_{s-2}):\ h\in\langle K,R\rangle\}$, of $2|\langle K,R\rangle|$ coordinates, does so.
\end{proof}

By Proposition~\ref{prop:pd}(b), these trials correct every error of weight at most $\min(\tau-1,t)$, and not every error of weight $\tau$ if $\tau\le t$. By Theorem~\ref{thm:GH}, the minimum distance of $\Phi(\C)$ is $N(p-1)/p=np^{s-2}(p-1)$, so $t=\lfloor(np^{s-2}(p-1)-1)/2\rfloor$. For odd $p$, $p^{s-2}(p-1)$ is even, and it is $2$ only for $p^s=9$. So $t=n-1$ if $p^s=9$, and $t\ge2n-1>n-1$ otherwise. For $p=2$ and $s\ge5$, $t\ge4n-1>2n-1$. In the last two cases the trials do not reach the packing radius, and other isometries are needed.
For $p^s=9$ and $p^s=16$, $t$ is $n-1$ and $2n-1$, so the trials reach it only if $\langle K,R\rangle=G$. For $p^s=8$, $t=n-1$, so they reach it only if $|\langle K,R\rangle|\ge n/2$.

\subsection{The examples}\label{sec:ex-dec}

\begin{example}[Example~\ref{ex:z9}, continued]\label{ex:z9-dec}
Here $E=3\Z_9$ and $Q_a=\id$. All the entries of $f$ lie in $E$, so $K=G$. By Theorem~\ref{thm:trials}, the trials are $\psi_x(w)=\Phi(x)+w\circ P_x$, with $P_x(z,y)=(gz,y)$, for $x=f_g+\lambda\uno\in\C_E$. For instance $P_{f_\omega}=(1,4,7)\allowbreak(2,5,8)\allowbreak(3,6,9)$ on the positions. As $\C$ is additive, $R=G$, and the $\tilde\pi_g$ are the same block permutations. So, for every trial, $P(J)$ is one of the sets $J$, $\omega J$ and $\omega^2J$, where $hJ=\{(hz,y):\ (z,y)\in J\}$. For the set $J$ of Example~\ref{ex:z9-info}, these are the disjoint sets of positions $\{1,2,6\}$, $\{4,5,9\}$ and $\{7,8,3\}$. So $\tau=3$, and the trials $\psi_{f_g}$, $g\in G$, correct every error of weight at most $2=t$, by Proposition~\ref{prop:pd}(b). For $J'=\{(1,0),(1,1),(\omega,0)\}$, the three sets are $\{1,2,4\}$, $\{4,5,7\}$ and $\{7,8,1\}$, and $\{1,4\}$ meets them all. So $\tau=2$, and the trials only correct one error.

Suppose that the codeword $x$ of Example~\ref{ex:z9-enc} is sent, and that two errors hit the positions $1$ and $6$. We receive
\[
r=(0,0,1,\,1,2,2,\,0,1,2).
\]
The identity trial encodes $r|_J=(0,0,2)$ as $\Phi(f_{\omega^2})=(0,0,0,\,2,2,2,\,1,1,1)$, at distance $4>t$ from $r$, so it fails. The trial $\psi_{f_\omega}$ gives
\[
\begin{aligned}
r'=\Phi(f_\omega)+r\circ P_{f_\omega}&=(0,0,0,\,1,1,1,\,2,2,2)+(1,2,2,\,0,1,2,\,0,0,1)\\
&=(1,2,2,\,1,2,0,\,2,2,0).
\end{aligned}
\]
It encodes $r'|_J=(1,2,0)$ as $\Phi(4\uno)=(1,2,0,\,1,2,0,\,1,2,0)$, at distance $2\le t$ from $r'$. So it succeeds, and it returns $(\Phi(4\uno)-\Phi(f_\omega))\circ P_{f_\omega}^{-1}=x$.
\end{example}

\begin{example}[Example~\ref{ex:z2z4}, continued]\label{ex:z2z4-dec}
Here $p^s=4$, so the $16$ trials $\psi_x$ of Proposition~\ref{prop:z4radius} correct every error of weight at most $\lfloor15/5\rfloor=3=t$. As $\C$ is additive, $R=G$ (Lemma~\ref{lem:kernel}(b)), and the eight permutations $\tilde\pi_g$, $g\in G$, also lie in $\PAut(\Phi(\C))$ (Corollary~\ref{cor:R}(b)). The permutation of $\tilde\pi_g$ maps the set $J$ of Example~\ref{ex:z2z4-info} to $g+J=\{(g+z,y):\ (z,y)\in J\}$. We checked by computer that the least size of a set of coordinates that meets the eight sets $g+J$ is $\tau=4$. So these eight permutations form a $3$-PD-set.
\end{example}

\begin{example}[Example~\ref{ex:bh84}, continued]\label{ex:bh84-dec}
Here $E=\Z_4$, $\C_E=\C$, and $Q_a(y)=y+a$ modulo $2$. By Theorem~\ref{thm:trials}, every codeword $x=f_g+\lambda\uno$ gives the trial $\psi_x(w)=\Phi(x)+w\circ P_x$, with $P_x(z,y)=(gz,\ y+x(z)\bmod2)$. By Corollary~\ref{cor:K}, these permutations form a group $\Pi_E$ of order $16$ that acts regularly on the $16$ positions, and $P_{x\star x'}=P_{x'}\circ P_x$. So $\Pi_E$ is generated by the permutations of the generators $a$ and $\uno$ of $(\C,\star)$:
\[
P_a=(1,3,6,7,9,11,14,15)(2,4,5,8,10,12,13,16),\qquad P_{\uno}=(1,2)(3,4)\cdots(15,16).
\]
The permutations from the kernel are the $\tilde\pi_g$, $g\in R=\{1,\xi^2,\xi^4,\xi^6\}$, as we checked (Corollary~\ref{cor:R}). For instance $\tilde\pi_{\xi^2}(w)=w\circ P$ with $P=(1,5,9,13)(2,6,10,14)(3,7,11,15)(4,8,12,16)$ on the positions.

Let $x$ be the codeword of Example~\ref{ex:bh84-enc}, and let $J$ be the set of Proposition~\ref{prop:exJ}, that is, the positions $1$, $2$, $3$, $4$ and $9$. Suppose that three errors occur, at the positions $1$, $9$ and $13$. The received word is
\[
r=(0,0,1,1,1,1,0,1,1,1,0,0,1,0,1,0).
\]
We take the trials $\psi_x$, $x=f_g+\lambda\uno$, in the order $(0,1),(0,\xi),(0,\xi^2),\dots$ of the labels $(\lambda,g)$.
\begin{itemize}
\item \emph{The first trial is the identity.} $r|_J=(0,0,1,1,1)$ gives $\lambda=0$ and $u\in\{4,7\}$, and the last symbol chooses $u=7$. So
\[
\enc_J(r|_J)=\Phi(f_{\xi^7})=\Phi(0,2,1,3,2,0,3,1)=(0,0,1,1,0,1,1,0,1,1,0,0,1,0,0,1),
\]
at distance $5>t$ from $r$. By Theorem~\ref{thm:criterion}, $r|_J$ contains errors.
\item \emph{The second trial is $\psi_a$.} It moves $J$ to $P_a(J)=\{3,4,5,6,11\}$, which contains no error. We have
\[
\begin{aligned}
\Phi(a)&=(0,0,0,1,1,0,0,0,1,1,1,0,0,1,1,1),\\
r\circ P_a&=(1,1,1,1,1,0,1,1,0,0,0,1,0,1,0,0),\\
r'=\psi_a(r)=\Phi(a)+r\circ P_a&=(1,1,1,0,0,0,1,1,1,1,1,1,0,0,1,1).
\end{aligned}
\]
Now $r'|_J=(1,1,1,0,1)$ gives $\lambda=2$ and $u\in\{1,6\}$, and the last symbol chooses $u=6$. So
\[
\enc_J(r'|_J)=\Phi(f_{\xi^6}+2\uno)=\Phi(2,3,0,1,2,3,0,1)=(1,1,1,0,0,0,0,1,1,1,1,0,0,0,0,1),
\]
at distance $3\le t$ from $r'$. So $r'|_J$ is correct. The algorithm returns $\psi_a^{-1}(\enc_J(r'|_J))=(\enc_J(r'|_J)-\Phi(a))\circ P_a^{-1}=x$, and the message is $x|_J=(1,0,1,1,0)$.
\end{itemize}
The map $\psi_a$ is not a permutation, and $P_a$ does not preserve $y$: as $a(\xi)=1$, it maps $(\xi,y)$ to $(\xi^2,y+1)$. Moreover $P_a\notin\PAut(\Phi(\C))$. By the paragraph after Theorem~\ref{thm:criterion}, this holds because $\Phi(a)\notin\ker(\Phi(\C))$: $\Phi(\uno)\in\Phi(\C)$, but $\Phi(a)+\Phi(\uno)\notin\Phi(\C)$. Indeed, the blocks of $1$, $\xi$ and $\xi^2$ of $\Phi(a)+\Phi(\uno)$ are $01$, $00$ and $11$. By Lemma~\ref{lem:gray}(a), it could only be $\Phi(v)$ with $v=f_g+\uno$, $f(g,\xi)=3$ and $f(g,\xi^2)=1$. No row of the matrix of Example~\ref{ex:bh84} has these values. The permutations from the kernel fail for this word. Indeed, the permutation of $\tilde\pi_g$ maps $J$ to $gJ=\{(gz,y):\ (z,y)\in J\}$. For $g=1,\xi^2,\xi^4,\xi^6$ these are the positions $\{1,2,3,4,9\}$, $\{5,6,7,8,13\}$, $\{9,10,11,12,1\}$ and $\{13,14,15,16,5\}$, and each of them contains an error. With these four permutations, the best $L$-normal information set only guarantees the correction of one error. With all the trials $\psi_x$ and this $J$, the least size of a set of coordinates that meets the $16$ sets $P_x(J)$ is $\tau=4$. So Algorithm~\ref{alg:dec} corrects every error of weight at most $3=t$, by Proposition~\ref{prop:pd}(b). The $8$ trials $\psi_{f_g}$, $g\in G$, already form a $3$-PD-set, and no $7$ of the $16$ trials do. The Gordon--Sch\"onheim bound \cite{Gor82,Sch64} also holds for trials, because, by Proposition~\ref{prop:pd}(a), the complements of the sets $P_x(J)$ in a $3$-PD-set cover all the sets of $3$ coordinates. Here it says that a $3$-PD-set of trials has at least $\lceil\frac{16}{11}\lceil\frac{15}{10}\lceil\frac{14}{9}\rceil\rceil\rceil=5$ elements.
\end{example}

\section{Conclusions and further research}\label{sec:open}

Systematic encoding and syndrome-free permutation decoding extend from the additive BHFP codes to the BHFP codes over $\Z_{p^s}$ whose Gray images are systematic. These codes have length $n=p^m$, but not every BHFP code of length $p^m$ is one of them. We gave explicit information sets and an encoding algorithm for additive codes, which include all codes with $n=p$, and for Kronecker products. The permutations of the propelinear structure that fix the code are those of the kernel, and the isometries that pass to the Gray image are those of $\C_E$. With them, Algorithm~\ref{alg:dec} decodes the Gray image.
For $p^s=4$, and for $s=1$, their permutations act regularly on the coordinates.

Finally, we emphasize that the decoding rests on the propelinear structure, unlike that of \cite{BBFV,TMV22}. Furthermore, the permutations of our trials need not be automorphisms of $\Phi(\C)$ (Example~\ref{ex:bh84-dec}). There, eight trials correct every error of weight up to $t=3$. For products of three or more copies of that code, the trials correct errors that defeat all the permutations from the kernel (Section~\ref{sec:decalg}). If $J$ is an information set, so is $P(J)$ for each trial $c+w\circ P$ (Lemma~\ref{lem:move}(a)). As the permutations of the trials act regularly for $p^s=4$ and for $s=1$, a search for information sets may fix one coordinate. This divides the number of candidate sets by $N/(m+s)$ (Examples~\ref{ex:nonsysodd} and~\ref{ex:nonsys32}).
We end with some open problems.

\begin{enumerate}[label=\arabic*.]
\item Characterize the BHFP codes whose Gray images are systematic. Is the Gray image of every BHFP code over $\Z_{3^s}$ with $n=3^m$ systematic?
\item For non-additive codes our encoding is a table of $p^sn$ entries, or the tables of the factors of a product. Find closed-form encodings for infinite families, as Example~\ref{ex:bh84-enc} does for one code.
\item For $s\ge2$ and $p^s\ne4$, find other isometries of $\Phi(\C)$ that move the coordinates more freely, and bound the size of PD-sets formed by the trials, as \cite{BV,TMV,RTMV} do for the Gray images of the additive codes and \cite{KMM10,KMM17} for the translations of the Reed--Muller codes.
\end{enumerate}

\section*{Funding}
J.~A.~Armario was partially supported by the Project PID2024-160735NB-I00 from the Ministry of Science and Innovation of the Government of Spain. I.~Bailera was partially supported by Gobierno de Arag\'on/FEDER through the recognized research group \'Algebra y Geometr\'{\i}a (E22\_26R).

\section*{Declaration of competing interest}
The authors declare no competing interests.

\section*{Data and code availability}
The scripts, data and outputs of all the computations are archived in Zenodo \cite{ABcode}. They are also at \url{https://github.com/Bailera/zps-propelinear-gh-codes}. The README says which script checks each result. The cocycle identity is tested on all the $n^3$ triples, with integers modulo $p^s$. Orthogonality is tested exactly with Lemma~\ref{lem:balanced} on the rows $f_l$, $l\ne1$. This suffices, because by~\eqref{eq:cocycle} the entry $(g,h)$ of $M_fM_f^*$ is $\zeta_k^{-f(l,h)}\sum_{z\in G}\zeta_k^{f(l,z)}$ with $l=gh^{-1}$. For $p^s=4$ some scripts also compute $M_fM_f^*$ numerically. Its entries lie in $\Z[i]$, so rounding gives them exactly. Information sets are tested by comparing the restrictions of all the codewords, and the search of Example~\ref{ex:nonsys32} goes through all the $67{,}945{,}521$ sets.

\section*{Declaration of generative AI and AI-assisted technologies in the manuscript preparation process}
During the preparation of this work the authors used Claude (Anthropic) in order to write and run the programs of the computations, and to draft parts of the text. After using this tool, the authors checked the proofs, the programs and the results, reviewed and edited the content as needed, and take full responsibility for the content of the article.

\end{document}